\documentclass[aps,pra,floatfix,groupedaddress,showpacs,nofootinbib,notitlepage,twocolumn,reprint,
]{revtex4-2}
\usepackage{times,bm,bbm,bbold,amssymb,amsmath,amsfonts,dsfont,cancel,graphics,graphicx,color}
\usepackage[normalem]{ulem}
\usepackage[usenames,dvipsnames]{xcolor}
\usepackage[colorlinks=true,citecolor=blue,linkcolor=blue,urlcolor=blue]{hyperref}

\DeclareFontFamily{OT1}{pzc}{}
\DeclareFontShape{OT1}{pzc}{m}{it}
              {<-> s * [1.25] pzcmi7t}{}
\DeclareMathAlphabet{\mathpzc}{OT1}{pzc}
                                 {m}{it}

\usepackage[T1]{fontenc} 
\usepackage{newtxtext,newtxmath} 

\def \[[{{[\hskip-1mm[}}
\def \]]{{]\hskip-0.9mm]}}
\newcommand{\ket}[1]{|#1\rangle}
\newcommand{\bra}[1]{\langle #1|}

\begin{document}
\title{Similar Correlations, Different Physics: Quantum Mixed Models and Optimal Quantum Predictions}
\author{ Sahar Alipour}
\email{sahar.alipour@aalto.fi}
\affiliation{Micro and Quantum Systems Group, Department of Electronics and Nanoengineering, Aalto University, Espoo
02150, Finland}
\author{ Ilkka Tittonen}
\affiliation{Micro and Quantum Systems Group, Department of Electronics and Nanoengineering, Aalto University, Espoo
02150, Finland}

\begin{abstract}
Statistical inference involves estimating unknown parameters and predicting random quantities from experimental data. While quantum estimation theory is well established, quantum prediction remains comparatively unexplored. Here, we introduce quantum linear mixed models and establish a general framework for predicting measurement outcomes on an inaccessible subsystem using measurements on an accessible one. We derive the optimal quantum predictor and show a quantum advantage for both prediction and estimation relative to classical models. We show that, while joint probability (correlation) in both classical and quantum settings is similar, the quantum model can surpass the classical limits of prediction and estimation due to quantum phases. In particular, for qubit observables, prediction error can be removed completely despite nonzero classical error. Finally, we introduce quantum nonlinear mixed models and show that nonlinearity can affect estimation and prediction differently: it can enhance estimation precision, whereas it may impair prediction. 
\end{abstract}
\maketitle
Statistical models provide a mathematical framework for relating noisy experimental data to the underlying parameters of a system. In mixed modeling, both fixed effects (unknown but non-random parameters) and random effects (stochastic variables with no predetermined value) \cite{book:LMM-genetic, Henderson, LairdWare, Robinson} are incorporated into the model. In a classical linear mixed model (CLMM), noisy data are linearly related on these effects. The two principal tasks in mixed models are to estimate fixed effects and predict random effects. In genomics, for example, environmental effects are fixed parameters and estimated, while breeding values are random and predicted from measured traits (phenotypes).

As quantum technologies advance, developing quantum approaches to statistical modeling, particularly in computational biology and bioinformatics, has become a central research direction \cite{Emani,Cordier,Aslam}. Currently, quantum technologies are being brought to such problems mainly as accelerators of classical computation, for instance for solving linear systems of equations, regression, and data fitting \cite{HHL,Wiebe,Schuld,Biamonte}. This speeds up the \textit{computation} of a classical model but leaves its statistical limits untouched. A different route is to make the observed systems themselves quantum, thereby developing a quantum mixed model, so that quantum resources can change the limits of statistical precision. For estimation this idea is mature: quantum estimation theory and quantum metrology deliver precision beyond classical bounds \cite{Helstrom76, Holevo, Paris, Caves, GLM2011, TothApellaniz, Degen, GLM2004, GillMassar, dissipativeCRB, convexity, continuity, Pezze-RMP,Escher,Elusive,Macieszczak,Jarzyna}. Prediction has no comparable formulation.

Quantum prediction, that is, forecasting the outcome of measuring one inaccessible system by measuring another, touches uncertainty relations in the presence of quantum memory \cite{Berta,Bagchi}, steering \cite{Reid,Cavalcanti,ReidRMP,Steering,steering-3}, and state discrimination \cite{BarnettCroke,BaeKwek}. It also has practical counterparts in imaging with undetected photons, restricted tomography, and the local detection of correlations \cite{Zeilinger-qimaging,qimaging_tomography,Buchleitner}. Yet it has not been formulated as a general theory with an optimal predictor and an error bound, in the way the symmetric logarithmic derivative and the quantum Cram\'er--Rao bound do for quantum estimation.

Here we build such a theory. We introduce quantum linear mixed models (QLMMs), in which every random variable becomes an observable on its own quantum system and its distribution is encoded in a quantum state. We derive the optimal quantum predictor and show that, unlike its classical counterpart, measuring it minimizes the prediction error over all possible bases. The central result is that a classical and a quantum model with the same joint probability distribution can differ in prediction error, with a quantum model achieving the lower one, down to zero for qubit observables. The reason is that the phases (coherence) of the quantum state, which have no classical analoge, control how distinguishable the conditional states of the accessible subsystem are. The same phases enhance estimation. Finally, we extend the framework to quantum nonlinear mixed models (QNLMMs) and find that nonlinearity can play opposite roles in estimation and prediction.

\section*{Results}
\textbf{Quantum linear mixed model.}
In a CLMM, an observation $y$ is related to a fixed effect $b$, a random effect $u$, and residual noise $e$ by
\begin{align}
y = X b+ Z u + e,
\label{eigenvalue-eq}
\end{align}
where $X$ and $Z$ are known design coefficients. The noise $e$ and the random effect $u$ are independent variables, with known \textit{a priori} distributions $p_E(e)$ and $p_U(u)$. We consider the model with one observation, one fixed effect, and one random effect. Extension to the model with multiple fixed and random effects is straightforward and is given in the Supplementary Information (SI).

To quantize the model we assign to each random variable a quantum system and an observable whose eigenvalues are the values the variable can take: we assign observable $\bm{U}=\sum_{u} u |u\rangle\langle u|$ on a Hilbert space $\mathcal{H}_U$ to the random effect and observable $\bm{E}=\sum_e e |e \rangle\langle e|$ on $\mathcal{H}_E$ to the noise. Here $\{|u \rangle\}$ ($\{|e \rangle\}$) form an arbitrary complete basis and each vector is assigned to a possible value of the random effect (noise). 

\begin{figure*}[tp]
\includegraphics[width=0.75\linewidth]{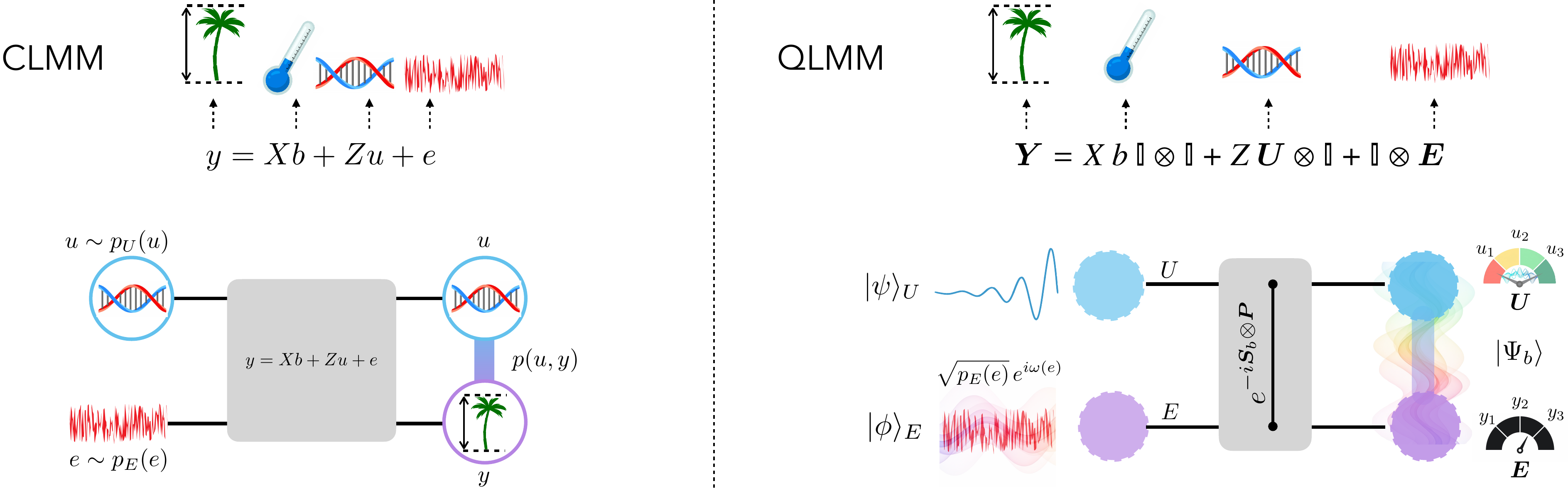}
\caption{\textbf{Classical and quantum linear mixed models.} Left: an observed data $y$ (a trait, e.g., the length of the tree) is linearly related to a fixed effect $b$ (environment temperature), a random effect $u$ (genetic information), and noise $e$. Right: to $u$, $e$, and $y$ are assigned observables $\bm{U}$, $\bm{E}$, and $\bm{Y}$. Distributions are encoded in the amplitudes of $\ket{\psi}_U$ and $\ket{\phi}_E$, whose phases have no classical counterpart. The controlled translation $e^{-i\bm{S}_b\otimes\bm{P}}$ imprints the classical joint distribution on $\ket{\Psi}$. The tasks are to estimate $b$ and to predict the outcome of $\bm{U}$ from measurements on $E$.}
\label{QLMM_fig1}
\end{figure*}

Therefore, the operator assigned to observation $\bm{Y}$ satisfies
\begin{align}
\bm{Y} =  X \, b \,\mathbbmss{I} \otimes \mathbbmss{I} + Z\, \bm{U} \otimes \mathbbmss{I}
+ \mathbbmss{I} \otimes \bm{E},
\label{operator-LMM-maintext}
\end{align}
where $\mathbbmss{I}$ is the identity operator.

The independence of $u$ and $e$ in the LMM is reflected by choosing an initial product state $|\Psi_0\rangle= |\psi\rangle_{U} \otimes |\phi\rangle_{E}$ in the QLMM, with $|\psi\rangle_{U}= \textstyle{\sum}_{u} e^{i\theta(u)} \sqrt{p_{U}(u)} \, |u\rangle$ and $|\phi\rangle_{E}=\textstyle{\sum}_{e} e^{i \omega(e)}\sqrt{p_{E}(e)}\, |e\rangle$, where the amplitudes reproduce the corresponding classical distributions \cite{Rudolph-Grover}. The phases $e^{i \theta(u)}$ and $e^{i \omega(e)}$ do not affect the resulting probability and have no classical counterpart. They represent a degree of freedom that can be exploited in the quantum model in order to improve estimation and prediction. 

The model is completed by applying the controlled translation $V=e^{-i\bm{S}_b\otimes\bm{P}}$ (also called ``quantum adder" or ``controlled shift") with the shift operator $\bm{S}_b: = X\,b\,\mathbbmss{I}+ Z\,\bm{U}$  and $\bm{P}$ the generator of translations on $E$ (``momentum'') \cite{book:Nielsen-Chuang,LloydBraunstein,Weedbrook,VBE}. This transformation maps the global observable $\bm{Y}$ onto the local subsystem, $V\bm{Y}V^\dagger=\mathbbmss{I}\otimes\bm{E}$, such that the observed data can be read out on $E$ alone. The joint state is transformed as
\begin{align}
|\Psi\rangle &= V |\Psi_0\rangle= \textstyle{\sum_{u, y}} e^{i \Theta(u,y)} \sqrt{p(u,y)}\, |u\rangle_{U} |y\rangle_{E},
\label{Vpsi}
\end{align}
where $p(u,y):= p_{U}(u) p_{E}(e(u,y))$ is the classical joint probability distribution and the phase $ \Theta(u,y)=\theta(u)+ \omega(e(u, y))$, with $e(u, y) := y- X b -Z u$. To avoid ambiguity, note that here $|y\rangle_E$ is the selected eigenvector of $\bm{E}$ whose corresponding eigenvalue is $y$. Estimating $b$ in the LMM becomes estimating a parameter of the unitary $V$ in the QLMM. Predicting $u$ becomes predicting the outcome of $\bm{U}$ on subsystem $U$ from measurements on the other subsystem $E$.

\begin{figure}[tp]
\includegraphics[width=0.95\linewidth]{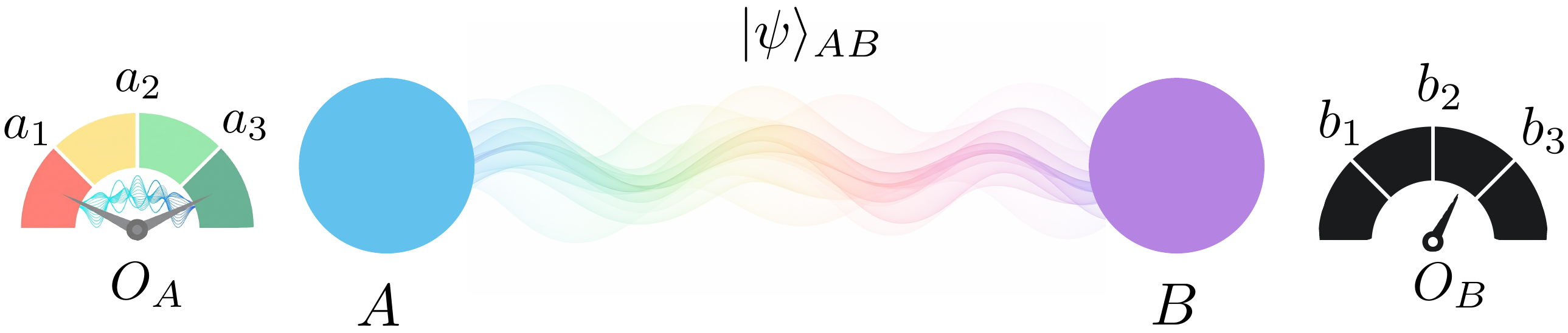}
\caption{\textbf{Quantum prediction.} The outcome of measuring an observable $O_A$ on an inaccessible subsystem $A$ is predicted by measuring subsystem $B$. 
}
\label{QLMM_fig2}
\end{figure}

\textbf{Optimal quantum prediction.}
Here we introduce a quantum formulation for prediction in a general bipartite system, so that the results apply well beyond mixed models. Consider a state $\varrho_{AB}$ on a joint Hilbert space $\mathcal{H}_A \otimes \mathcal{H}_B$ and an observable $O_A$ on subsystem $A$, which cannot be measured directly. Instead, we are restricted to performing measurements on subsystem $B$ and using their outcomes to predict the results of measuring $O_A$. So, we measure $B$ with some orthogonal projectors $\{\Pi_j^B\}$ and assign a real-valued prediction $b_j$ to outcome $j$. This defines the quantum predictor $O_B=\sum_j b_j\Pi^B_j$ (Fig.~\ref{QLMM_fig2}).  To obtain the optimal predictor, we minimize the mean squared error 
$\epsilon=\mathrm{Tr}[(O_A\otimes \mathbbmss{I}-\mathbbmss{I}\otimes O_B)^2 \varrho_{AB}]$ 
over all $O_B$ observables. The optimal predictor satisfies a Sylvester equation \cite{Sylvester}
\begin{align}
K_B = (O_B \varrho_B+\varrho_B O_B)/2,
\label{sylvester}
\end{align}
which has the same structure as the equation defining the symmetric logarithmic derivative (SLD) in quantum estimation, and $K_B := \mathrm{Tr}_{A}[(O_A\otimes \mathbbmss{I}) \varrho_{AB}]$. Writing $\varrho_B=\sum_i \lambda^{B}_i |\lambda^{B}_i\rangle\langle \lambda^{B}_i|$ the solution of this equation, i.e.,  the optimal predictor $O^{\ast}_B$, and the resulting error are
\begin{align}
O^{\ast}_B &= 2 \textstyle{\sum_{m,n}} \frac{\langle \lambda^{B}_m | K_B | \lambda^{B}_n\rangle}{\lambda^{B}_m+ \lambda^{B}_n} |\lambda^{B}_m\rangle \langle \lambda^{B}_n|,
\label{BQP-main}\\
\epsilon^{(\mathrm{Q})}&=\mathrm{Tr}[O_A^2 \varrho_A] - \mathrm{Tr}[O_B^{\ast} K_B].
\label{OPE}
\end{align}
For $\langle O_A\rangle_{\varrho_A}=\mathrm{Tr}[O_A \varrho_A]=0$ (which is usually the case in the LMMs), the term $\mathrm{Tr}[O_A^2 \varrho_A]$ equals the uncertainty $\Delta^2O_A$, which is the error of a constant guess. The second term in $\epsilon^{(\mathrm{Q})}$ is the error reduction gained from measurements on $B$ and is nonnegative, hence $\epsilon^{(\mathrm Q)} \leqslant\Delta^2 O_A$ or equivalently the dimensionless normalized error $\epsilon^{(\mathrm Q)}/\Delta^2 O_A \leqslant 1$ (this also holds for $\langle O_A\rangle_{\varrho_A}\neq0$; see the SI).

The eigenprojectors of $O_B^{\ast}$ give the optimal measurement basis and its eigenvalues are the best predictions. The eigenvalues are equal to the conditional expectation values, $b_j=\mathrm{Tr}[O_A \varrho_{A|{\Pi}^B_j}]$, where $\varrho_{A|{\Pi}^B_j}$ is the state of $A$ conditioned on $j$th outcome on $B$ (see the SI). Thus, the error $\epsilon^{(\mathrm{Q})}$ is equivalent to the mean conditional variance 
\begin{align}
\epsilon^{(\mathrm{Q})} &= \textstyle{ \sum}_j  p_j (\mathrm{Tr}[O^2_A  \varrho_{A| \Pi^B_j}]- \mathrm{Tr}[O_A  \varrho_{A| \Pi^B_j}]^2),
\label{MSE-2}
\end{align}
where $p_j= \mathrm{Tr}[\Pi^{B}_j \varrho_{AB}]$ is the probability of obtaining the $j$th result. These expressions for the error and the predicted values resemble the classical results for the best possible prediction. However, an important subtlety should be noted: in classical settings, the prediction error $\epsilon^{(\mathrm{C})}$ is obtained in a measurement basis fixed by the model. In a quantum setting, however, we find the optimal measurement basis over all possible measurements, thus, 
$\epsilon^{(\mathrm{Q})} \leqslant \epsilon^{(\mathrm{C})}$ (see Methods).

\textbf{Phases overcome the classical prediction limit.} We now apply this general prediction theory to the QLMM, with $A\to U$, $B\to E$, $O_A\to\bm{U}$, and assuming that $b$ is known. We note that Eq.~\eqref{Vpsi} can be rewritten as a decomposition
\begin{equation}
|\Psi\rangle=\textstyle{\sum}_u e^{i\theta(u)}\sqrt{p_U(u)}\,|u\rangle\otimes |\tilde\phi(u)\rangle,
\label{Vpsi-correlation}
\end{equation}
where the states $|\tilde\phi(u)\rangle=\sum_ye^{i\omega(e(u,y))}\sqrt{p_E(e(u,y))}\,|y\rangle$ are the conditional states of $E$ given $u$. Therefore, prediction becomes a distinguishability problem; the more orthogonal are the conditional states, the smaller is $\epsilon^{(\mathrm{Q})}$. If the conditional states are exactly orthogonal, Eq.~\eqref{Vpsi-correlation} is a Schmidt decomposition with quantum correlations that are beyond the classical joint probability, making the perfect prediction possible. This can be seen also through the relations $\varrho_{E} = \textstyle{\sum}_{u} p_{U}(u) |\tilde{\phi}(u)\rangle \langle \tilde{\phi}(u)|$ and $K_E=\sum_uu\,p_U(u)\ket{\tilde\phi(u)}\bra{\tilde\phi(u)}$. With full orthogonality, $\varrho_E$ becomes diagonal and hence $O_E^\ast=\sum_uu\ket{\tilde\phi(u)}\bra{\tilde\phi(u)}$ and $\epsilon^{(\mathrm{Q})}=0$. 

Classically, distinguishability is limited by the overlap of the conditional distributions given by their Bhattacharyya coefficient $F^{(\mathrm{C})}[p(y|u'),p(y|u)]:=\sum_y\sqrt{p(y|u')p(y|u)}$ \cite{BC-distance}, which is nonzero for any noise with overlapping support, where in the mixed model $p(y | u)= p_{E}(e(u,y))$. Quantum mechanically, the overlap is $F^{(\mathrm{Q})}[|\tilde{\phi}(u)\rangle,|\tilde{\phi}(u')\rangle]=|\langle \tilde{\phi}(u) |\tilde{\phi}(u')\rangle|=|\sum_y\sqrt{p(y|u')p(y|u)}\,e^{i[\omega(e(u',y))-\omega(e(u,y))]}|$, which is the quantum fidelity of the two conditional states. In the quantum case, the phases can make the positive and negative contributions in the fidelity cancel out. For a qubit observable, with two eigenvalues $u_1$ and $u_2$, assuming that the noise is continuous, this cancellation is always achievable. 

\begin{figure}[tp]
\includegraphics[width=0.8\linewidth]{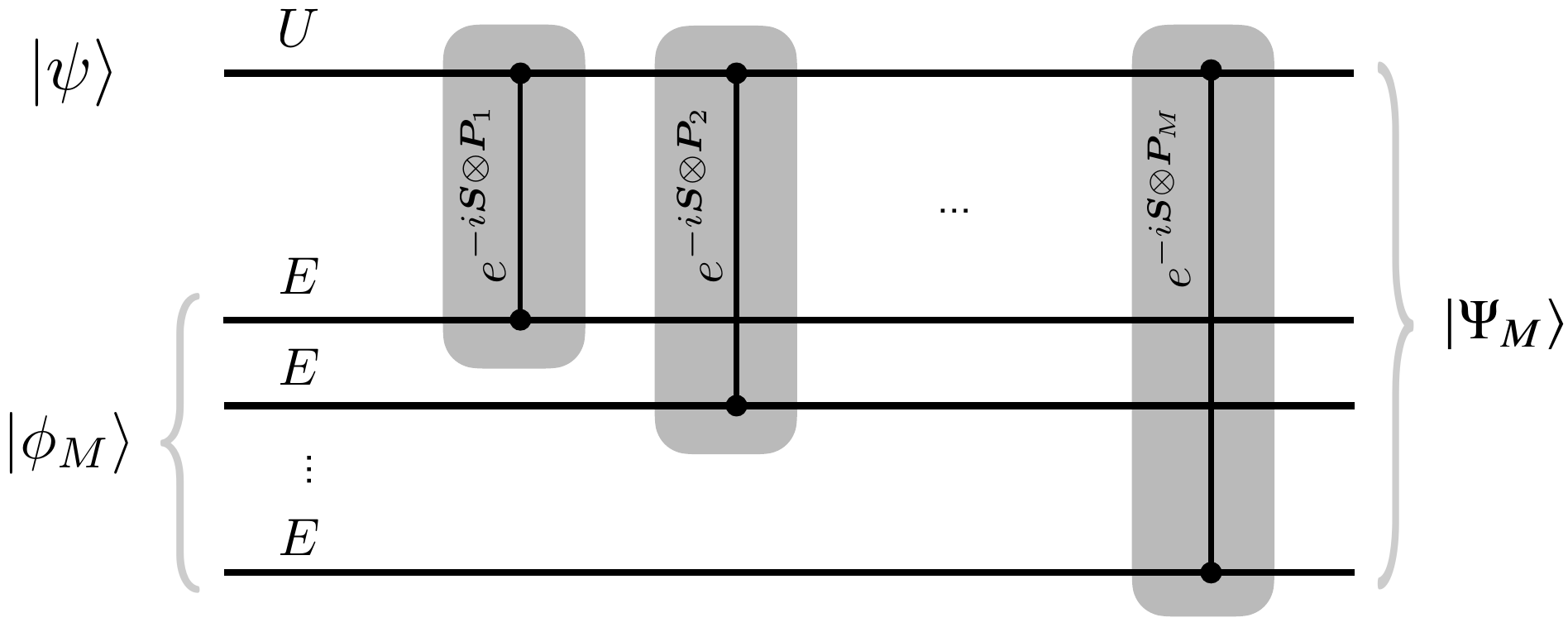}
\caption{\textbf{Repetition on $M$ copies of $E$.}  Repeated controlled translations with a shared $U$ and $M$ systems $E$ lead to an increase in the $UE$ entanglement in $|\Psi_M\rangle$. Hence, the overlap decays exponentially with $M$ and improves the prediction task. 
}
\label{qpredict-repetition}
\end{figure}

By repeatedly applying the controlled translation on $M$ copies of $E$ (Fig.~\ref{qpredict-repetition}), the conditional states become $\ket{\tilde\phi(u)}^{\otimes M}$ and their overlaps exponentially decay with $M$ and are bounded as $F^{(\mathrm{Q})}[|\tilde{\phi}(u)\rangle,|\tilde{\phi}(u')\rangle]^M\leqslant F^{\mathrm{(C)}}[p(y|u'),p(y|u)]^M$. The quantum overlap is, thus, never larger than the classical one, and the prediction becomes arbitrarily accurate as $M$ grows.

\begin{figure*}[t]
\centering
\begin{tabular}{@{}c@{\hspace{4mm}}c@{\hspace{3mm}}c@{}}
\includegraphics[width=0.62\columnwidth]{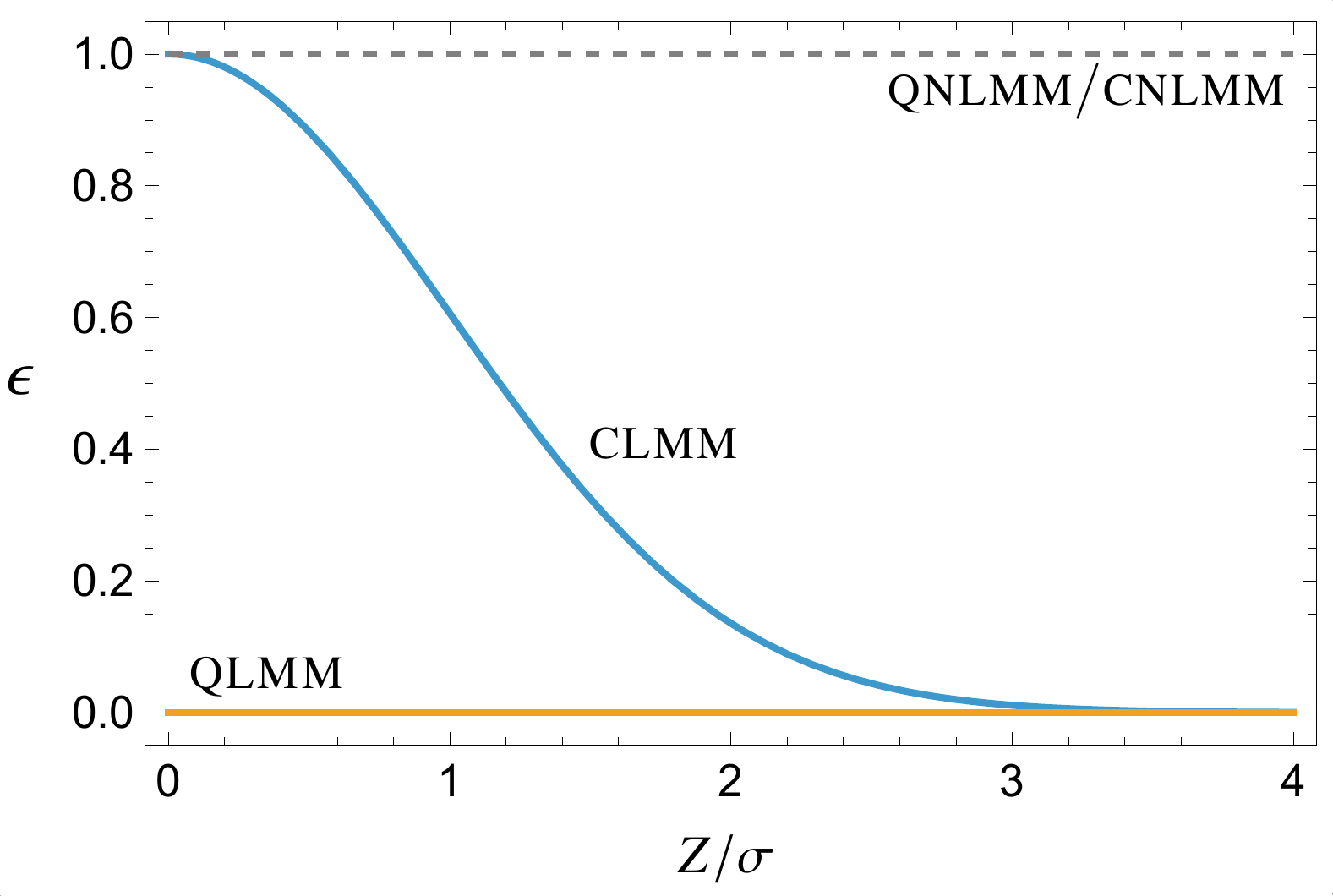} & \includegraphics[width=0.62\columnwidth]{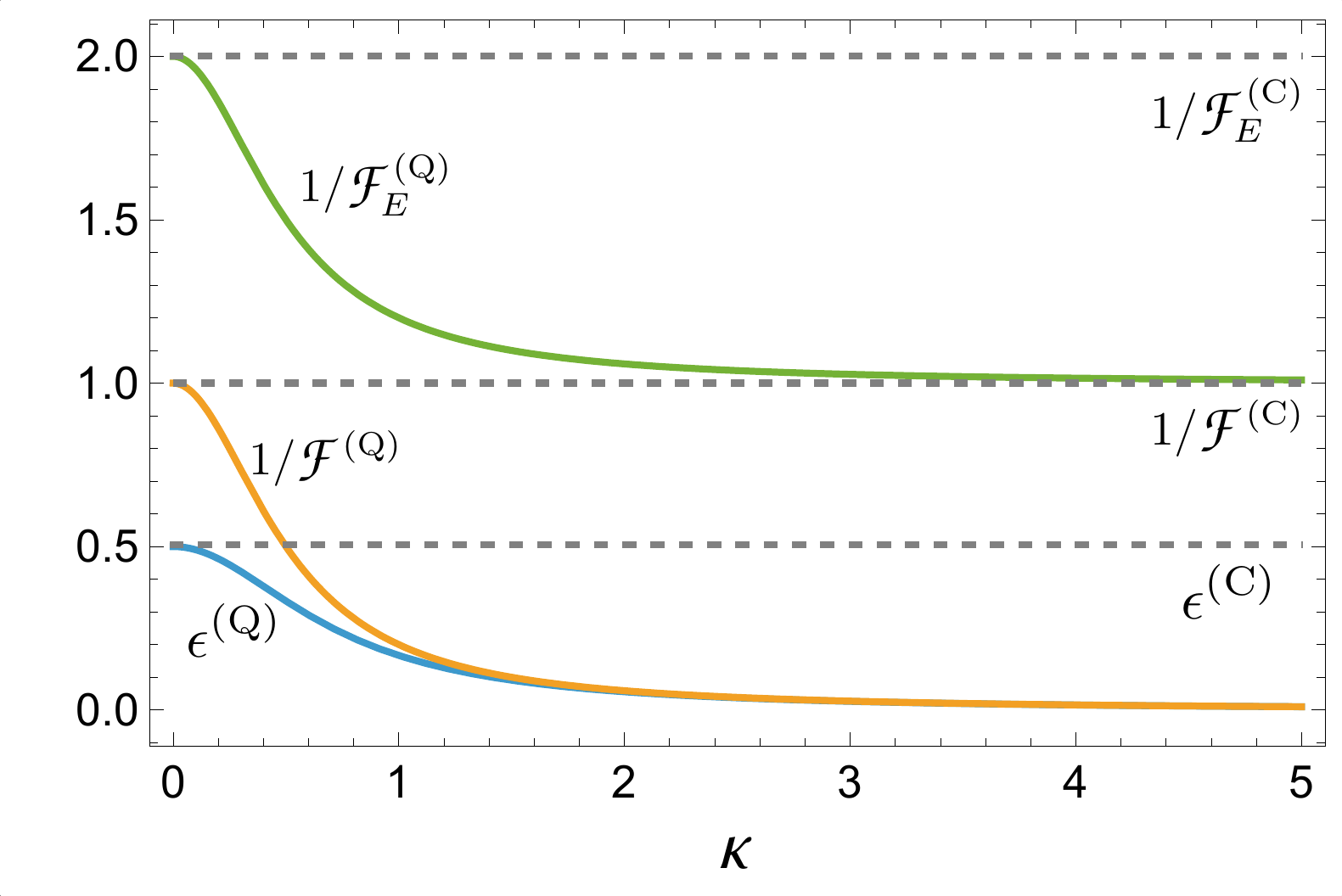} &  \includegraphics[width=0.62\columnwidth]{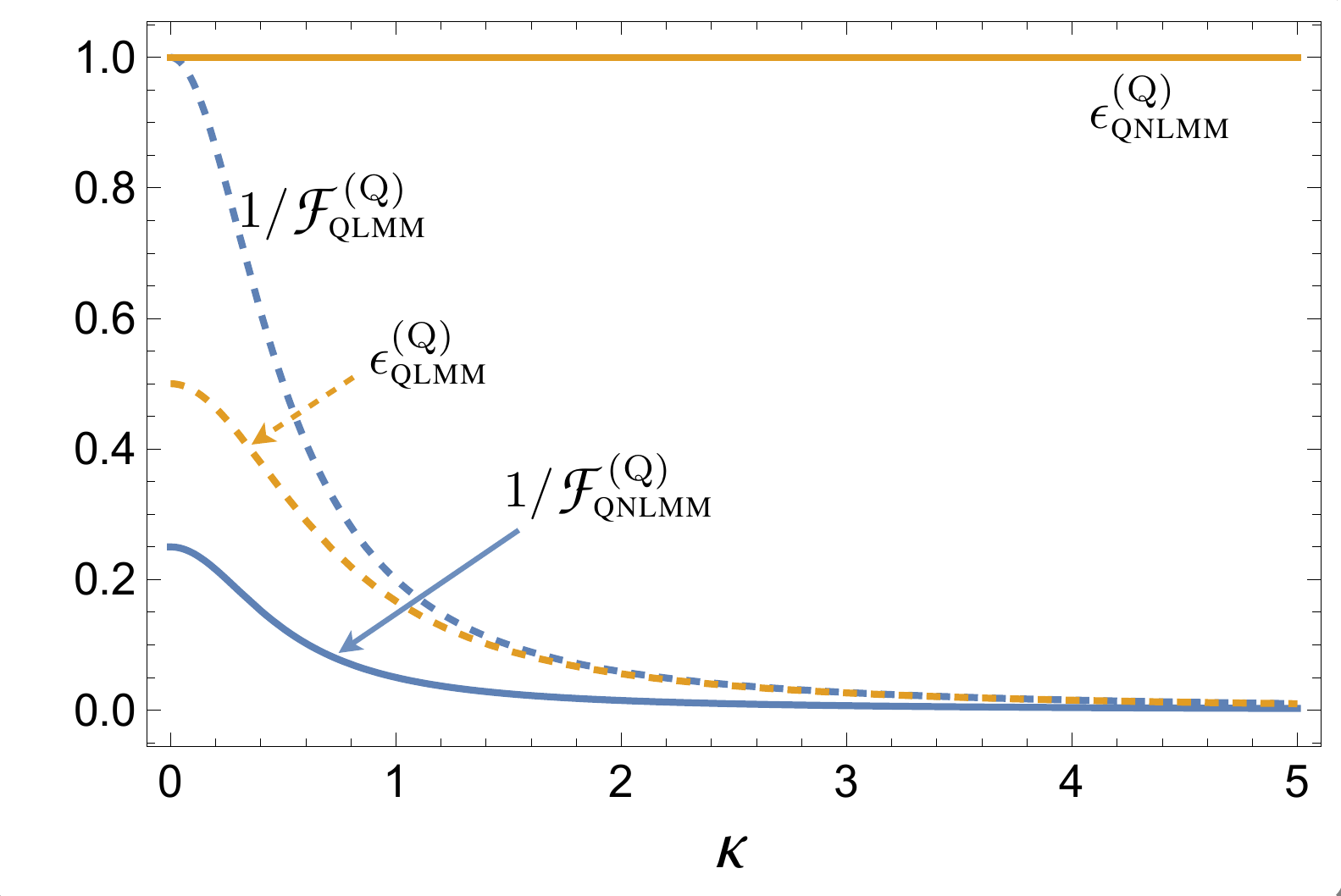} \\
(a) & (b) & (c)
\end{tabular}
\caption{\textbf{Quantum vs. classical prediction and estimation.} 
(\textbf{a}) Example~I with binary random effect $u_{1,2}=\mp1$: overlap of the conditional states versus $Z/\sigma$. The classical overlap (CLMM) is nonzero in the linear model. With tuned phases the quantum overlap in the linear model (QLMM) vanishes, implying perfect prediction in this case. For a non-injective nonlinear model (QNLMM/CNLMM) both classical and quantum overlaps are equal to $1$. 
(\textbf{b}) Example~II ($X=Z=\sigma=\tau=1$): prediction error $\epsilon^{(\mathrm{Q})}$, estimation error $1/\mathpzc{F}^{(\mathrm{Q})}$ with access to the total system, and $1/\mathpzc{F}_E^{(\mathrm{Q})}$ with access to $E$ only vs. $\kappa$. The classical values are those at $\kappa=0$. 
(\textbf{c}) Example~III: Comparison of the errors in the QLMM and QNLMM vs. $\kappa$. In the QNLMM the prediction error stays at the prior variance $\tau^2$ (equal to the CNLMM and no gain from measurements) while the QLMM error is lower than the classical value. For estimation, in the QNLMM the QFI of the total system is higher than in the linear model (less estimation error than in the QLMM). With access to $E$ only, the QNLMM carries no information about $b$.
}
\label{fig:examples}
\end{figure*}

\textit{Example I: Binary random effect.---}Let $u$ take two values $u_1,u_2$ with probabilities $q$ and $1-q$, and let $e$ be Gaussian with variance $\sigma^2$. Let $\Delta=Z(u_2-u_1)$ and $D(e)=\omega(e+\Delta)-\omega(e)$, such that the fidelity is $F^{(\mathrm{Q})}=  \sum_e \sqrt{p_E(e)p_E(e+\Delta)}\, e^{iD(e)}$. Choosing $D(e)=0$ for $e\leqslant e_0$ and $D(e)=\pi$ for $e>e_0$, with $e_0$ being the median of $\sqrt{p_E(e)p_E(e+\Delta)}$ values, gives $F^{(\mathrm{Q})}=0$ and hence \textit{zero} prediction error. For Gaussian noise the classical overlap is $\exp[-Z^2(u_2-u_1)^2/8\sigma^2]>0$, which implies that the classical error never vanishes (Fig.~\ref{fig:examples}a). This is while the two models have the same joint probability distribution and only the phases differ (Methods).

\emph{Example II: Gaussian distributions.---}Take Gaussian $p_U=\mathcal{N}(0,\tau^2)$ and $p_E=\mathcal{N}(0,\sigma^2)$, $\theta(u)=0$, and $\omega(e)=\kappa\ln[p_E(e)/p_E(0)]=-\kappa e^2/2\sigma^2$. Defining $\tilde\kappa:=1+4\kappa^2$, the optimal predictor is $O_E^\ast=\alpha(\bm{E}-Xb)+\beta\bm{P}$, where $\alpha=Z\tau^2\tilde\kappa/(\sigma^2+Z^2\tau^2\tilde\kappa)$ and $\beta=4\kappa Z\tau^2\sigma^2/(\sigma^2+Z^2\tau^2\tilde\kappa)$. The optimal predictor contains the operator $\bm{P}$ in addition to $\bm{E}$, which means that in contrast to the classical case, the optimal measurement is no longer a measurement in the eigenbasis of $\bm{E}$ alone. The quantum prediction error is obtained as $\epsilon^{(\mathrm{Q})}=\tau^2\sigma^2 / (\sigma^2+Z^2\tau^2\tilde\kappa)$.
Setting $\tilde\kappa=1$ gives the classical error. Increasing the phase scaling factor $\kappa$ leads to $\epsilon^{(\mathrm{Q})}\to0$ asymptotically (Fig.~\ref{fig:examples}b). With $M$ copies of subsystem $E$, the estimation and prediction errors are modified by replacing $\tilde{\kappa} \to M \tilde{\kappa}$ in the separable case and $\tilde{\kappa} \to M^2 \tilde{\kappa}$ in the entangled case. This indicates that the phases can play the role of repetition, even with a single copy.

\textbf{Phases enhance estimation.} Quantum estimation theory establishes a fundamental precision limit on estimating $b$ through the quantum Cram\'{e}r-Rao bound $(\delta b)^2 \geqslant 1/\mathpzc{F}^{(\mathrm{Q})}$, where $\delta b $ is the error in estimating the fixed-effect parameter $b$ and $\mathpzc{F}^{(\mathrm{Q})}$ is the quantum Fisher information (QFI) \cite{Helstrom76,Holevo,Paris, Caves,GLM2004}. The SLD, $L_b$, is the solution of the equation $\partial_b \varrho(b) = (L_b \varrho(b) + \varrho(b) L_b)/2$ and the QFI in terms of the SLD is $\mathpzc{F}^{(\mathrm{Q})}=\mathrm{Tr}[\varrho(b) L_{b}^2]$, where $\varrho(b)$ is the state of the system. In the QLMM, the state of the system is $|\Psi\rangle$ [Eq.~\eqref{Vpsi}] for which $L_b= - 2 i V \big[X \mathbbmss{I} \otimes \bm{P}, |\Psi_0 \rangle\langle \Psi_0  |\big] V^{\dag}$, hence $\mathpzc{F}^{(\mathrm{Q})} = 4 X^2 \Delta_{\varrho_{E_0}}^2 \bm{P}$.
 Here 
$\Delta_{\varrho_{E_0}}^2 \bm{P}$ is the variance of $\bm{P}$ with respect to the reduced state $\varrho_{E_0} = \mathrm{Tr}_U[|\Psi_0\rangle\langle \Psi_0|]= |\phi\rangle\langle\phi|$. Evaluating the momentum variance yields
\begin{align}
\mathpzc{F}^{(\mathrm{Q})}&= \mathpzc{F}^{(\mathrm{C})}+ 4 X^2\,\mathrm{Var}_{E}\big(\partial_e \omega (e)\big),
\label{QFI-QMM}
\end{align}
where $\mathpzc{F}^{(\mathrm{C})}= X^2 \textstyle{\sum}_e \,(\partial_e p_{E}(e))^2 /p_{E}(e)$ is the classical Fisher information (CFI) of the joint distribution and the second term, introducing a quantum advantage, is the variance of the phase gradient.

With $M$ separable copies of $E$, the QFI is $4MX^2\Delta_\phi^2\bm{P}$ (shot-noise scaling). If we start with an entangled state $\ket{\phi^g_M}=\sum_kg(k)\ket{k}^{\otimes M}$ in the momentum basis, $\bm{P}|k\rangle = k |k\rangle$, where $g(k)$ is the Fourier transform of the amplitude of $\ket{\phi}$, we reach the Heisenberg scaling $\mathpzc{F}^{(\mathrm{Q})}_M=4X^2M^2\mathrm{Var}_g(k)$ (Methods).

For the estimation part of Example II, the QFI with access to the total system is $\mathpzc{F}^{(\mathrm{Q})}=X^2\tilde\kappa/\sigma^2$, so the phase scaling factor improves estimation (Fig.~\ref{fig:examples}b). When measurements are restricted to $E$, $\mathpzc{F}_E^{(\mathrm{Q})}=X^2\tilde\kappa/(\sigma^2+Z^2\tau^2\tilde\kappa)$, which saturates to a finite value as $\tilde\kappa\to\infty$. In this example the restricted estimation and prediction errors are linked by $1/\mathpzc{F}_E^{(\mathrm{Q})}=Z^2\tau^4X^{-2}(\tau^2-\epsilon^{(\mathrm{Q})})^{-1}$. However, it should be noted that such a monotonic relation is not a general feature (see the section on Example I in Methods). Classical values are obtained by setting $\tilde\kappa=1$ in the corresponding QFIs.

\textbf{Nonlinearity plays opposite roles in estimation and prediction.} Most real-world processes are nonlinear. This makes nonlinear mixed model an important class in statistical inference. We introduce the QNLMM by
$\bm{Y} =  f(\bm{S}_b) \otimes \mathbbmss{I} + \mathbbmss{I} \otimes \bm{E}$. The joint distribution is generated by $V_f=e^{-i f(\bm{S}_b) \otimes \bm{P}}$ and the total state is similar to Eq.~\eqref{Vpsi-correlation}, with the difference that in the conditional states $e(u,y)$ is replaced by $e_f(u,y):= y-f(X b + Z u)$. The  QFI in this case is obtained as 
\begin{align}
\mathpzc{F}^{(\mathrm{Q})} 
= 4 X^2 \big(\langle f'^2(\bm{S}_b) \rangle_{\psi} \langle \bm{P}^2 \rangle_{\phi}- \langle f'(\bm{S}_b) \rangle_{\psi}^2 \langle \bm{P} \rangle_{\phi}^2 \big).
\end{align}
This indicates that through its slope $f'$, nonlinearity can enhance estimation. Prediction, however, depends on $f$ differently. If $f$ is non-injective, with $f(Xb+Zu)=f(Xb+Zu')$ for $u\neq u'$, then $|\tilde\phi_f(u)\rangle=|\tilde\phi_f(u')\rangle$. These states cannot be distinguished by any measurement or phase choice, and perfect prediction is impossible even as $M\to\infty$. Here, the slope plays no helpful role. Example III makes this explicit. 

\textit{Example III: Nonlinear Gaussian model.---}Take the Gaussian model with $f(x)=x^2$ and $b=0$ and probabilities and parameters as in Example~II. Hence $|\tilde\phi_f(u)\rangle=|\tilde\phi_f(-u)\rangle$, which gives $K_E=O_E^\ast=0$ and $\epsilon^{(\mathrm{Q})}=\tau^2$, meaning that measuring $E$ tells us nothing about $u$, regardless of the value of $\kappa$. Estimation, in contrast, improves, $\mathpzc{F}^{(\mathrm{Q})}_{\textsc{qnlmm}}=4Z^2\tau^2\mathpzc{F}^{(\mathrm{Q})}_{\textsc{qlmm}}$ (Fig.~\ref{fig:examples}c). Thus, unlike Example~II, here a larger QFI of the total system does not imply better prediction. For a qubit observable, we see similar results: if $f(Xb+Zu_1)\neq f(Xb+Zu_2)$, a phase construction similar to the linear case can still give vanishing prediction error, whereas if the two values coincide, $\Delta=f(Xb+Zu_2)-f(Xb+Zu_1)$ vanishes and no phase helps.

\section*{Conclusion and discussion}
We have introduced QLMMs and formulated the associated quantum estimation and prediction problems. Classically, the linear model equation defines how to  change the variables on the product of the initially independent distributions to obtain the joint distribution. In the
QLMM it becomes a relation between observables, and the change of variables becomes a controlled translation applied to the product state, producing a correlated state with the same joint statistics. The phases of this state have no classical counterpart.

We have also formulated quantum prediction as a theory on its own and then applied it on quantum mixed models. For a pure joint state, prediction becomes a distinguishability problem between the conditional states of the accessible subsystem given the value of the inaccessible
observable. Perfect distinguishability is achieved through an entangled state, which lets measurements on one system reduce the prediction error below the quantum uncertainty of the inaccessible observable. Tuning phases can be used to control this overlap and cancel it, so a two-level observable can perfectly be predicted despite continuous noise. They can also play the role of repetition, improving prediction even with a single copy and increase the quantum Fisher information, so coherence helps both tasks. Nonlinearity acts differently: estimation is sensitive to the slope of the nonlinear function, prediction to whether it distinguishes the values of the random variable, so estimation gains do not carry over to prediction.

Several aspects still remain open. The robustness of the quantum strategy to nonoptimal phases and mixed states has yet to be established. Applying the model to real data sets and implementing the mixed-model circuit will bring challenges of their own, such as to problem size and state preparation, which we plan to address in future work. The controlled translation can be implemented on continuous-variable platforms such as photonic and motional modes \cite{LloydBraunstein,Weedbrook}, and finite-dimensional versions would suit qubit and qudit hardware. Extending the framework to several random effects (SI) and to non-commuting observables would connect it more closely to steering and to tomography with restricted access.

Mixed models are used across many fields, and prediction is central to diverse areas, in particular machine learning \cite{predict-ML}. Our results show that a quantum version of a mixed model can outperform its classical counterpart in prediction, which opens a route to quantum-enhanced prediction where the quantity of interest can be accessed only through a correlated subsystem.


\clearpage
\appendix

\section*{Methods}
\textbf{Joint eigenbasis and construction of $|\Psi\rangle$.} Because $[\bm{U},\bm{E}]=0$, every product vector $\ket{u}\otimes\ket{e}$ is an eigenvector of $\bm{Y}$, Eq.~\eqref{operator-LMM-maintext}, with eigenvalue $y=Xb+Zu+e$. The eigenvalue $y$ is degenerate: for each $u$ there is an $e(u,y)=y-Xb-Zu$ that gives the same $y$. The joint eigenvectors are $\ket{y,u}=\ket{u}\otimes\ket{e(u,y)}$ and $\bm{Y}=\textstyle{ \sum_{u,y}}y |y, u \rangle\langle y, u|$. 
The controlled translation maps the eigenvectors as
\begin{equation}
V\,\ket{u}_U\ket{e(u,y)}_E=\ket{u}_U\ket{y}_E,
\label{eq:Vmap}
\end{equation}
where $\ket{y}_E$ is the eigenvector of $\bm{E}$ with eigenvalue $y$ and should not be confused with an eigenvector of $\bm{Y}$.

 This equation shows that the entire linear structure in the QLMM is encoded through the unitary $V$: determined by the shift operator $\bm{S}_b$, eigenvalues of $\bm{E}$ are linearly transformed to the eigenvalues of $\bm{Y}$, and $V\bm{Y}V^\dagger=\mathbbmss{I}\otimes\bm{E}$.
 
Changing variables from $e$ to $y$ in $\ket{\phi}_E$ leads to
\begin{align}
|\phi\rangle_{E}= \textstyle{\sum_y}\, e^{i\omega (e(u,y))} \sqrt{ p_{E}(e(u,y))}\, |e (u,y) \rangle,
\end{align}
which gives $\ket{\Psi}$ of Eq.~\eqref{Vpsi}, where the squared coefficients are equivalent to the classical conditional probability 
$ p_{E} (e(u,y)) \equiv p (y|u)$, 
and the basis $\{|e(u, y)\rangle\}$ can be viewed as the conditional basis.

\textbf{Derivation of the optimal predictor.} Expanding the mean squared error gives $\epsilon=\mathrm{Tr}[O_A^2\varrho_A]-2 \mathrm{Tr}[O_BK_B]+\mathrm{Tr}[O_B^2\varrho_B]$. A variation $\delta O_B$ changes $\epsilon$ by $2\mathrm{Tr}\{\delta O_B[\tfrac12(O_B\varrho_B+\varrho_BO_B)-K_B]\}$, so the stationarity point of the variation is obtained when Eq.~\eqref{sylvester} is satisfied. For a full-rank $\varrho_B$, the equation has the unique solution of Eq.~\eqref{BQP-main}, which can also be written as $O_B^\ast=2\int_0^\infty ds\,e^{-s\varrho_B}K_Be^{-s\varrho_B}$\cite{Sylvester}. At the optimum $\mathrm{Tr}[O_B^{\ast2}\varrho_B]=\mathrm{Tr}[O_B^\ast K_B]$, which gives the expression for $\epsilon^{(\mathrm{Q})}$ in Eq.~\eqref{OPE}. For a fixed projective basis, the best predictions are the conditional means and the error is the mean conditional variance, Eq.~\eqref{MSE-2}. The classical error $\epsilon^{(\mathrm{C})}$ is the error of one particular projective measurement on $B$, the basis fixed by the model, while $\epsilon^{(\mathrm{Q})}$ is the minimum over all of them; hence $\epsilon^{(\mathrm{Q})}\leqslant\epsilon^{(\mathrm{C})}$. Full proofs are in the SI.

\textbf{Example I: Binary random effect.} 
Assume $\bm{U}=u_1 |u_1\rangle\langle u_1|+u_2 |u_2\rangle\langle u_2|$ is a qubit observable and $|\psi\rangle= \sqrt{q} |u_1\rangle+ \sqrt{1-q} |u_2\rangle$ is a qubit state. Setting $\theta(u)=0$  and $e \sim \mathcal{N}(0,\sigma)$, we obtain that the overlap $\langle\tilde\phi(u_1)|\tilde\phi(u_2)\rangle=  \sum_e \sqrt{p(e)p(e+\Delta)}\, e^{iD(e)}$ vanishes by an explicit choice of phase function $\omega(e)=\pi\,\max\big(0,\Big\lceil\tfrac{e+\Delta/2}{\Delta}\Big\rceil-1\big)$, where $\lceil x \rceil$ is the ceiling function. With the chosen phases $\epsilon^{(\mathrm{Q})}$ becomes zero (details in the SI). 

\textbf{Example II: Quantum Fisher information.} For pure state of Eq.~\eqref{Vpsi}, $\mathpzc{F}^{(\mathrm{Q})}=4X^2\Delta^2_\phi\bm{P}$, 
where the momentum operator in continuous space is $\bm{P}=-i\partial_e$ and $\phi= \ket{\phi}\langle \phi|$ is the initial noise state. An explicit calculations show that  $\langle\bm{P}\rangle=\langle\partial_e\omega\rangle$ and $\langle\bm{P}^2\rangle=\tfrac14\sum_e(\partial_ep_E)^2/p_E+\langle(\partial_e\omega)^2\rangle$, which gives Eq.~\eqref{QFI-QMM}. For $M$ separable copies $\bm{P}$ in the QFI formula is replaced by $\bm{P}_{\mathrm{tot}}=\sum_i\bm{P}^{(i)}$, where $\bm{P}^{(i)}$ is the momentum of the $i$th copy.  Hence the variance $\Delta^2_\phi\bm{P}_{\mathrm{tot}}= M\Delta^2_\phi\bm{P}^{(i)}$. For the entangled input the global transformation acts as $e^{-i\bm{S}_b\otimes\bm{P}_{\mathrm{tot}}}$, and $\bm{P}_{\mathrm{tot}}\ket{k}^{\otimes M}=Mk\ket{k}^{\otimes M}$ gives $\Delta^2\bm{P}_{\mathrm{tot}}=M^2\mathrm{Var}_g(k)$ (SI).

\textbf{Example III: Details of the nonlinear examples.} 
\textit{Example I (contd.)---}If $f$ is noninjective such that $f(Xb+Zu_1)=f(Xb+Zu_2)= :s_b(u)$, we find $|\Psi\rangle= |\psi\rangle \otimes e^{-i s_b(u)\bm{P}}|\phi\rangle$ and $\varrho_E=e^{-i s_b(u)\bm{P}}|\phi\rangle \langle\phi| e^{i s_b(u)\bm{P}}$. Hence $K_E= (u_1 q+ u_2 (1-q)) \varrho_E \equiv \langle \bm{U} \rangle_{\varrho_U} \varrho_E$, where $\langle \bm{U} \rangle_{\varrho_U}= u_1 q+ u_2 (1-q)$. In this case, the optimal predictor $O_E^{\ast}= \langle \bm{U} \rangle_{\varrho_U} \mathbbmss{I}$ is proportional to identity (constant guess). Therefore $\epsilon^{\mathrm{(Q)}} = \Delta^2_{\varrho_U}\bm{U}= q(1-q)(u_2-u_1)^2$, i.e., measurements on $E$ do not gain any information about measuring $\bm{U}$. 

For estimating $b$ in the nonlinear case, one should be careful that while the value of $f$ is equal for both $u_1$ and $u_2$, its derivative can differ, $f'(Xb+Zu_1)\neq f'(Xb+Zu_2)$. By accessing to subsystem $E$ one can obtain $\mathpzc{F}_{E}^{(\mathrm{Q})}=4 c^2 X^2\Delta_\phi^2\bm{P}$, where $c=q f'(Xb+Zu_1)+(1-q) f'(Xb+Zu_2)$. This leads to an enhancement in estimation precision when $c^2 \geqslant 1$ in the QNLMM compared to the QLMM. Access to the total system leads to $\mathpzc{F}^{(\mathrm{Q})}= 4 X^2 [d\, \Delta_{\phi}^2 \bm{P}  -  q(1-q) (\delta f')^2 \langle \bm{P} \rangle_{\phi}^2]$
where $d= \big(q [f'(Xb+Zu_1)]^2 + (1-q)  [f'(Xb+Zu_2)]^2\big)$ and $\delta f'= f'(Xb+Zu_1)-f'(Xb+Zu_2)$ (see the SI).

\textit{Example II (contd.)---}For $f(x)=x^2$ and $b=0$, $e_f(u,y)=y-Z^2u^2$ is even in $u$, so $\ket{\tilde\phi_f(u)}=\ket{\tilde\phi_f(-u)}$ and $K_E=\sum_uu\,p_U(u)\ket{\tilde\phi_f(u)}\bra{\tilde\phi_f(u)}=0$ for symmetric $p_U$. Hence $O_E^\ast=0$ and $\epsilon^{(\mathrm{Q})}=\tau^2$. In this case $\mathpzc{F}^{(\mathrm{Q})}_{\textsc{qnmm}}=4Z^2\tau^2\mathpzc{F}^{(\mathrm{Q})}_{\textsc{qlmm}}$ and $\mathpzc{F}_E^{(\mathrm{Q})}=X^2Z^{-2}\tau^{-4}(\tau^2-\epsilon^{(\mathrm{Q})})$ in the restricted case when only system $E$ is accessible (SI).
\\
\\
\textbf{Data availability}
\\
No datasets were generated or analyzed in this study.
\\
\\
\textbf{Acknowledgements}
\\
The authors acknowledge the Business Finland for funding through the ``Rise to Challenge'' Program Q-GEN Quantum Computing Applications for Future Genomes and Biomaterials (Grant No. 590/31/2026) and A. Marchesin for assistance in the Q-GEN project management. We also thank I. Strand\'{e}n for providing his helpful notes on linear mixed models in breeding.
\\
\\
\textbf{Author contributions}
\\
The core idea of the project was proposed and developed by S. A. Both authors contributed to the analysis and writing of the manuscript. 
\\
\\
\textbf{Competing interests}
\\
The authors have no competing interests. 
\\
\\
\textbf{Additional information}
\\
Supplementary Information accompanies this paper.


\clearpage
\onecolumngrid
\section*{Supplementary Information}
\section{Optimization of the mean squared error for the best quantum predictor}
To determine the optimal operator $O_B$ that minimizes the error, we note that
\begin{align}
\epsilon&=\mathrm{Tr}[(O_A\otimes \mathbbmss{I}-\mathbbmss{I}\otimes O_B)^2 \varrho_{AB}]\nonumber\\
&=\mathrm{Tr}[(O_A^2\otimes \mathbbmss{I}+\mathbbmss{I}\otimes O_B^2-2 \, O_A \otimes O_B) \varrho_{AB}]\nonumber\\
&=\mathrm{Tr}[O_A^2~\varrho_A]+\mathrm{Tr}[O_B^2~\varrho_B] -2 \mathrm{Tr}_B[K_B~O_B],
\label{mse}
\end{align}
where $\varrho_A=\mathrm{Tr}_B[\varrho_{AB}]$ and $\varrho_B=\mathrm{Tr}_A[\varrho_{AB}]$ are the reduced states of the subsystems and 
\begin{align}
K_B:=\mathrm{Tr}_A[(O_A\otimes \mathbbmss{I})~\varrho_{AB}]
\label{sigma_B-SI}
\end{align}
 is an effective Hermitian operator on subsystem $B$ (Note: $K_B= \mathrm{Tr}_A[O_A~\varrho_{AB} +  \varrho_{AB} O_A] /2$).
 \\
 \\
Variation of each term in $\epsilon$ with respect to variation on $O_B$ is obtained as follows:
\begin{align}
\delta_{O_B} \mathrm{Tr}[O_B^2~\varrho_B] &= \mathrm{Tr}[(O_B+\delta_{O_B})^2~\varrho_B]- \mathrm{Tr}[O_B^2~\varrho_B]\nonumber\\
&=\mathrm{Tr}[(O_B \varrho_B+\varrho_B O_B) \delta_{O_B}],
\end{align}
and
\begin{align}
\delta_{O_B}\mathrm{Tr}_B[K_B~O_B] 
&= \mathrm{Tr}_B[K_B~\delta_{O_B}].
\end{align}
The error is minimized when 
\begin{align}
\delta \epsilon&= \mathrm{Tr}[(O_B \varrho_B+\varrho_B O_B- 2 K_B) \delta_{O_B}]= 0,
\end{align}
which leads to 
\begin{align}
K_B = \frac{O_B \varrho_B+\varrho_B O_B}{2},
\label{SLD-eq=Prediction}
\end{align}
a Sylvester equation \cite{Sylvester}. To find its solution we obtain the elements of the both hand sides of the above equations in the eigenbasis of $\varrho_B=\sum_i \lambda^{B}_i |\lambda^{B}_i\rangle\langle \lambda^{B}_i|$, which gives the optimal ``quantum predictor '' as 
\begin{align}
O^{\ast}_B = 2 \textstyle{\sum_{m,n}} \frac{\langle \lambda^{B}_m | K_B | \lambda^{B}_n\rangle}{\lambda^{B}_m+ \lambda^{B}_n} |\lambda^{B}_m\rangle \langle \lambda^{B}_n|.
\label{BQP}
\end{align}
Equivalently, an integral form of the solution is given by
\begin{align}
O_B^{\ast}= 2 \textstyle{\int}_0^{\infty} ds \, e^{-s \varrho_B} \mathrm{Tr}_A[(O_A\otimes \mathbbmss{I})~\varrho_{AB}]\, e^{-s \varrho_B}.
\end{align}
\\
Using the Sylvester relation in Eq.~\eqref{mse}, the optimal prediction error is obtained as $\epsilon^{(\mathrm{Q})}= \mathrm{Tr}[O_A^2 \varrho_A] -\mathrm{Tr}_B[K_B~O_B^{\ast}]$.
From the above equation the optimal mean squared error is
\begin{align}
\epsilon^{(\mathrm{Q})}&= \mathrm{Tr}[O_A^2 \varrho_A] -\mathrm{Tr}_B[K_B~O_B^{\ast}]
\label{MSE-SI}
\\
&= \mathrm{Tr}[O_A^2 \varrho_A] -\mathrm{Tr}_B[O^{\ast^2}_B \varrho_B]\\
&= \mathrm{Tr}[O_A^2 \varrho_A] -2 \textstyle{\sum_{mn}}\frac{|\langle \lambda^{B}_m| {K_B}|\lambda^{B}_n\rangle|^2}{\lambda^{B}_m+\lambda^{B}_n}.
\label{QMSE}
\end{align}

Interestingly, the optimal operator is unbiased. Taking the trace of Eq.~\eqref{sigma_B-SI} gives $\mathrm{Tr}[K_B]=\langle O_A \rangle_{\varrho_A}$, and taking the trace of Eq.~\eqref{SLD-eq=Prediction} gives $\mathrm{Tr}[K_B]=\langle O_B\rangle_{\varrho_B}$, so that $\langle O_B^{\ast} \rangle_{\varrho_B} = \langle O_A \rangle_{\varrho_A}$. Defining $\widetilde{O}^{\ast}_B:=O_B^{\ast}-\langle O_A \rangle_{\varrho_A}\mathbbmss{I}_B$, which has zero mean, we have $O_B^{\ast}= \langle O_A \rangle_{\varrho_A} \mathbbmss{I}_B + \widetilde{O}^{\ast}_B$ and therefore
$\mathrm{Tr}_B[K_B~O_B^{\ast}] =  \langle O_A \rangle_{\varrho_A}^2 + \mathrm{Tr}_B[K_B~\widetilde{O}_B^{\ast}]$.
Inserting this into Eq.~\eqref{MSE-SI}, the optimal error can be written as
\begin{align}
\epsilon^{(\mathrm{Q})}&= \langle O_A^2\rangle_{\varrho_A}-  \langle O_A \rangle_{\varrho_A}^2 -\mathrm{Tr}_B[K_B \widetilde{O}^{\ast}_B]\nonumber\\
&=\Delta^2 O_A-\mathrm{Tr}_B[K_B \widetilde{O}^{\ast}_B],
\end{align}
where $\Delta O_A=(\langle O^2_A \rangle_{\varrho_A} - \langle O_A \rangle^2_{\varrho_A})^{1/2}$ is the uncertainty of $O_A$. It is the prediction error achievable without any measurement data (the best constant guess is $\langle O_A\rangle_{\varrho_A}$), whereas the second term is the reduction of the error obtained from measurements on subsystem $B$. Since $K_B=\langle O_A \rangle_{\varrho_A}\varrho_B+\tfrac12(\widetilde{O}^{\ast}_B\varrho_B+\varrho_B\widetilde{O}^{\ast}_B)$ and $\langle\widetilde{O}^{\ast}_B\rangle_{\varrho_B}=0$, one has 

\begin{align}
\mathrm{Tr}_B[K_B \widetilde{O}^{\ast}_B]=\mathrm{Tr}[\varrho_B\widetilde{O}^{\ast2}_B]\geqslant0,
\end{align}
hence 
\begin{align}
\epsilon^{(\mathrm{Q})}\leqslant\Delta^2O_A.
\label{sigma_B_SM}
\end{align}

To compare the error expression with the known key elements in quantum estimation theory, here $O_B^{\ast}$ looks to have a similar role as the SLD and the second term in Eq.~\eqref{QMSE} is akin to the QFI with $K_B$ playing the role of density matrix derivative with respect to the parameter to be estimated. 

\textit{Remark: Connection to the conditional expectation}.---Given the optimal predictor in Eq.~\eqref{BQP} we can obtain its eigenvectors $\Pi^{B}_j$ and eigenvalues $b_j$ as the optimal measurement basis and the optimal predicted values for measuring $O_A$ respectively. Given the spectral decomposition of $O_B^{\ast}= \sum_j b_j \Pi^{B}_j$ and the fact that $O_B^{\ast}$ satisfies Eq.~\eqref{SLD-eq=Prediction}, we can obtain 
\begin{align}
\mathrm{Tr}[\Pi^B_j K_B \Pi^B_j]&=(\mathrm{Tr}[\Pi^B_j O_B \varrho_B \Pi^B_j] + \mathrm{Tr}[\Pi^B_j \varrho_B O_B \Pi^B_j])/2\nonumber\\
\mathrm{Tr}_A\big[(O_A \otimes \mathbbmss{I}) \mathrm{Tr}_B[\Pi^B_j \varrho_{AB} \Pi^B_j]\big] &= b_j \mathrm{Tr}[ \Pi^B_j \varrho_B],
\end{align}
from which the eigenvalues follow:
\begin{align}
b_j= \mathrm{Tr}_A\big[(O_A \otimes \mathbbmss{I}) \varrho_{A|\Pi^B_j} \big],
\label{bj-condexpect}
\end{align}
where 
\begin{align}
\varrho_{A|\Pi^B_j}=\frac{\mathrm{Tr}_B [\Pi^{B}_j \varrho_{AB} \Pi^{B}_j]}{\mathrm{Tr}[\Pi^{B}_j \varrho_{AB}]}
\end{align}
is the conditional state of subsystem $A$, conditioned on outcome $j$ on subsystem $B$ and $p_j= \mathrm{Tr}[\Pi^{B}_j \varrho_{AB}]$ is its probability. Substituting $O_B^{\ast}=\sum_j b_j \Pi_j^{B}$ with $b_j$ from Eq.~\eqref{bj-condexpect}
into Eq.~\eqref{mse} we can obtain another form for $\epsilon^{(\mathrm{Q})}$ as the average conditional variance of $O_A$, i.e., 
\begin{align}
\epsilon^{(\mathrm{Q})}&= \textstyle{\sum}_j p_j \mathrm{Var}_j[O_A]\nonumber\\
&\equiv \textstyle{ \sum_j  p_j \big(\mathrm{Tr}[O^2_A  \varrho_{A|\Pi^B_j}]- \mathrm{Tr}[O_A  \varrho_{A|\Pi^B_j}]^2\big)
}.
\label{MSE-2-SI}
\end{align}

\textit{Remark: Connection with the QFI}.---The second term in the above relation is reminiscent of the quantum Fisher information relation if $K_B$ is the derivative of the density matrix of the system with respect to the parameter to be estimated.

\section{An explicit proof for $\epsilon^{(\mathrm{Q})} \leqslant \epsilon^{(\mathrm{C})}$}

Classical prediction error of a random variable $u$ by using observation results $y$ is obtained by inserting the optimal classical predictor (the conditional mean: $\sum_i u_i p(u_i | y_j)$) into the mean squared error, which leads to the mean conditional variance as
\begin{align}
\epsilon^{(\mathrm{C})} &=  \textstyle{\sum}_{u} u^2 p(u) - \textstyle{\sum}_{y}\, p(y) \big(\textstyle{\sum}_{u} u p(u|y)\big)^2.
\label{class-MSE}
\end{align}
Now if the system is a joint quantum mechanical system with the joint density matrix $\varrho_{AB}$, where measurements are performed on subsystem $B$ and random variable $u$ is related to an observable on subsystem $A$, we have $p(u,y) = \mathrm{Tr}[\Pi_u \otimes \Pi_y \, \varrho_{AB}]$, $p(u|y)=\mathrm{Tr}[\Pi_u \, \frac{\Pi_y \varrho_{AB} \Pi_y}{\mathrm{Tr}[\Pi_y \varrho_{AB} \Pi_y]}]=\mathrm{Tr}[\Pi_u \, \frac{\Pi_y \varrho_{AB} \Pi_y}{\mathrm{Tr}[\Pi_y \varrho_{B}]}]$, and $p_y=\mathrm{Tr}[\Pi_y \varrho_{B}]$
the same classical error can be rewritten as 
\begin{align}
\epsilon^{(\mathrm{C})}
&= \textstyle{\sum}_{u} u^2 p(u) - \textstyle{\sum}_{y}\, p(y) \big(\textstyle{\sum}_{u} u p(u|y)\big)^2\nonumber\\
&=\textstyle{\sum}_{u, y}\, u^2 \mathrm{Tr}[\Pi_y \varrho_{B}] \mathrm{Tr}[\Pi_u \, \frac{\Pi_y \varrho_{AB} \Pi_y}{\mathrm{Tr}[\Pi_y \varrho_{B}]}\, \Pi_u] - \textstyle{\sum}_{y}\, \mathrm{Tr}[\Pi_y \varrho_{B}] \mathrm{Tr}[(\textstyle{\sum}_{u} u \,\Pi_u) \, \frac{\Pi_y \varrho_{AB} \Pi_y}{\mathrm{Tr}[\Pi_y \varrho_{B}]} ]^2\nonumber\\
&=\textstyle{\sum}_{u, y}\, u^2  \mathrm{Tr}[\Pi_u \otimes \Pi_y \varrho_{AB} \Pi_u \otimes \Pi_y]
 - \textstyle{\sum}_{y}\, \mathrm{Tr}[(\textstyle{\sum}_{u} u\, \Pi_u) \Pi_y \varrho_{AB} \Pi_y]^2/ \mathrm{Tr}[\Pi_y \varrho_{B}].
\end{align}
Defining $O_A= \sum_u u\Pi_u$ and using $\sum_y \Pi_y = \mathbbmss{I}$ we find
\begin{align}
\epsilon^{(\mathrm{C})}
&= \mathrm{Tr} [O^2_A \otimes \mathbbmss{I} \varrho_{AB}]
 - \textstyle{\sum}_{y} \mathrm{Tr}[O_A \, \Pi_y \varrho_{AB} \Pi_y]^2 / \mathrm{Tr}[\Pi_y \varrho_{B}]\nonumber\\
 &= \mathrm{Tr} [O^2_A  \, \varrho_{A}]
 - \textstyle{\sum}_{y} \mathrm{Tr}_B\big[ \Pi_y \mathrm{Tr}_A[ O_A \varrho_{AB}] \Pi_y\big]^2 / \mathrm{Tr}[\Pi_y \varrho_{B}].
\end{align}
If we define a Hermitian operator $O^{\ast}_B$ such that satisfies $\mathrm{Tr}_A[ O_A \varrho_{AB}] = (O^{\ast}_B \varrho_B+\varrho_B O^{\ast}_B)/2$, then we can rewrite the above equation as 
\begin{align}
\epsilon^{(\mathrm{C})}
 &= \mathrm{Tr} [O^2_A  \, \varrho_{A}]
 - \textstyle{\sum}_{y} \mathrm{Tr} \big[ \Pi_y (O^{\ast}_B \varrho_B+\varrho_B O^{\ast}_B) \Pi_y\big]^2 / (4\mathrm{Tr}[\Pi_y \varrho_{B}])\nonumber\\
 &= \mathrm{Tr} [O^2_A  \, \varrho_{A}]
 - \textstyle{\sum}_{y} |\mathrm{Re}( \mathrm{Tr} [\Pi_y O^{\ast}_B \varrho_B]) |^2 / \mathrm{Tr}[\Pi_y \varrho_{B}],
\end{align}
where $\mathrm{Re}(\circ)$ is real part of $\circ$. Now noting that $\mathrm{Tr} [\Pi_y O^{\ast}_B \varrho_B] =\mathrm{Tr} [\sqrt{\varrho_B} \; \Pi_y O^{\ast}_B \sqrt{\varrho_B}] 
$, we can find by using the Cauchy-Schwarz inequality
\begin{align}
|\mathrm{Re}( \mathrm{Tr}_B [\Pi_y O^{\ast}_B \varrho_B]) |^2 &\leqslant |\mathrm{Tr}_B [\Pi_y O^{\ast}_B \varrho_B] |^2 \nonumber\\
&=|\mathrm{Tr} [\sqrt{\varrho_B} \; \Pi_y O^{\ast}_B \sqrt{\varrho_B}] |^2 \nonumber\\
&\leqslant \mathrm{Tr} [\varrho_B \Pi_y] \mathrm{Tr}[O^{\ast 2}_B \varrho_B].
\end{align}
Therefore
\begin{align}
\epsilon^{(\mathrm{C})} &= \mathrm{Tr} [O^2_A  \, \varrho_{A}]
 - \textstyle{\sum}_{y} |\mathrm{Re}( \mathrm{Tr} [\Pi_y O^{\ast}_B \varrho_B]) |^2 / \mathrm{Tr}[\Pi_y \varrho_{B}]\nonumber\\
 & \geqslant \mathrm{Tr} [O^2_A  \, \varrho_{A}] - \mathrm{Tr}[O^{\ast 2}_B \varrho_B] =: \epsilon^{(\mathrm{Q})},
\end{align}
proves that the classical prediction error is always higher than a value $\epsilon^{(\mathrm{Q})}$ which is independent of the chosen measurement basis and is obtained from the system properties and the operator to be predicted. Hence, the minimum prediction error is a fundamental quantum mechanical property of the system. The bound is achievable when $\Pi_y$ is the eigenprojector of $O^{\ast}_B$.
\section{Details of the calculation of the optimal mean square prediction error for the QLMM}
The mean square prediction error for the QLMM is obtained by replacing $O_A$ with $\bm{U}$ and 
\begin{align}
\epsilon^{(\mathrm{Q})} = \mathrm{Tr}_{UE} [ (\bm{U}\otimes \mathbbmss{I} - \mathbbmss{I}\otimes O^{\ast}_{E})^2 \varrho_{UE} ].
\end{align}
Expanding this expression gives
\begin{align}
\epsilon^{(\mathrm{Q})} = \mathrm{Tr}[(\bm{U}^2 \otimes \mathbbmss{I})\varrho_{UE}] - 2\,\mathrm{Tr}[(\bm{U} \otimes O_{E}^{\ast})\varrho_{UE}] + \mathrm{Tr}[(\mathbbmss{I} \otimes {O_{E}^{\ast}}^2)\varrho_{UE}].
\end{align}
We first evaluate the first term,
\begin{align}
    \mathrm{Tr}[(\bm{U}^2 \otimes \mathbbmss{I})\varrho_{UE}] = \langle \psi | \bm{U}^2 | \psi \rangle = \textstyle{\sum_u }u^2 p_{U}(u).
\end{align}
From Eq.~\eqref{sigma_B-SI} we obtain
\begin{align}
\mathrm{Tr}[(\bm{U} \otimes O_{E}^{\ast})\varrho_{UE}] = \mathrm{Tr}_{E}[ O_{E}^{\ast} K_{E} ],
\end{align}
and from Eq.~\eqref{SLD-eq=Prediction} we have
\begin{align}
\mathrm{Tr}[(\mathbbmss{I} \otimes {O_{E}^{\ast}}^2)\varrho_{UE}] = \mathrm{Tr}_{E}[ {O_{E}^{\ast}}^2 \varrho_{E} ] = \mathrm{Tr}_{E} [ O_{E}^{\ast} K_{E} ].
\end{align}
Combining these results, we obtain 
\begin{align}
\epsilon^{(\mathrm{Q})} &= \textstyle{\sum_u }u^2 p_{U}(u) - \mathrm{Tr}_{E}[ O_{E}^{\ast} K_{E} ]\nonumber\\
&= \textstyle{\sum_u }u^2 p_{U}(u) - \textstyle{\sum_u }u \, p_{U}(u) \, \langle \tilde{\phi}(u) | O_{E}^{\ast} | \tilde{\phi}(u) \rangle.
\end{align}

\section{Details of the comparison of the prediction error in the CLMM and QLMM }
\label{comp-Q-C}

\textit{Classical framework.---}The classical prediction error, i.e., the mean conditional variance in Eq.~\eqref{MSE-2} in the main text is given by 
\begin{align}
\epsilon^{(\mathrm{C})}= \textstyle{\sum}_u p_{U}(u)\textstyle{\sum}_y p(y|u)\,\big(u-\hat u(y)\big)^2 =\textstyle{\sum}_y p(y)\,\mathrm{Var}(u\,|\,y),
\end{align}
where $\mathrm{Var}(u\,|\,y),$ is the conditional variance defined as $\mathrm{Var}(u\,|\,y)= \sum_u p(u|y)(u-\hat{u})^2$. Here $\hat{u}(y)$ is the predicted value for $u$ conditioned on $y$. The classical prediction error $\epsilon^{(C)}_{\textsc{mse}}$ vanishes if and only if every $y$ fixes $u$, that is, iff $p(u|y) = \delta (u- \hat{u}(y))$, which means the support of conditional probability distributions $p(y|u)$ are disjoint for two different $u$. Equivalently their Bhattacharyya overlap vanishes
\begin{align}
F[p(y | u') , p(y | u)]=\textstyle{\sum}_y\sqrt{p(y|u)\,p(y|u')}=0, \quad \text{for all } u\neq u'.
\end{align}
Thus, we can also use $F[p(y|u), p(y|u')]$ as another measure for the prediction error.

\textit{Quantum framework.---}In the quantum setting we have 
\begin{align}
  |\Psi\rangle=\textstyle{\sum}_u \sqrt{p_{U}(u)}\,|u\rangle\otimes|\tilde\phi(u)\rangle,
\end{align}
 and the error vanishes if and only if there is an observable $O_{E}$ such that $(\bm U\otimes\mathbbmss{I}-\mathbbmss{I}\otimes O_{E})|\Psi\rangle=0$. This happens when $|\tilde\phi(u)\rangle$'s are eigenvectors of $O_{E}$, i.e., 
\begin{align}
  O_{E}\,|\tilde\phi(u)\rangle=u\,|\tilde\phi(u)\rangle, \quad \forall u.
\end{align}
Because the eigenvectors of a Hermitian operator with different eigenvalues are orthogonal, they must satisfy
\begin{align}
  \langle\tilde\phi(u)|\tilde\phi(u')\rangle=0, \quad \text{for}~~ u\neq u'.
\end{align}
This orthogonality condition is equivalent to
\begin{align}
\textstyle{\sum}_y e^{i [\omega(e(u,y))-\omega(e(u',y))]}\sqrt{p(y|u)p(y|u')}=0,
\end{align} 
which can yield a vanishing prediction error even when the classical prediction error $F[p(y | u') , p(y | u)]>0$ is nonzero.
\\

\textit{Phase tuning for optimal predictability of a qubit operator (two discrete values of $u$).---}From the definition $|\tilde{\phi}(u)\rangle = e^{-i (Xb+Zu) \bm{P}}|\phi\rangle$, hence $\langle\tilde\phi(u')|\tilde\phi(u)\rangle= \langle\phi| e^{-i Z(u-u')\bm{P}}|\phi\rangle= \sum_e \sqrt{p(e)p(e+Z(u-u'))}\, e^{i(\omega(e+Z(u-u'))-\omega(e)}$. 
To ease the notation we first define $\Delta: =Z(u-u')$, and $c(e):=\sqrt{p_E(e)\,p_E(e+\Delta)}$. Hence the overlap is
\begin{align}
\langle\tilde\phi(u')|\tilde\phi(u)\rangle=\textstyle{\int} de\,c(e)\,e^{iD(e)},
\label{overl}
\end{align}
where
\begin{align}
D(e)=\omega(e+\Delta)-\omega(e).
\end{align}
When $u$ takes only two discrete values, to make the integral vanish (achieving exact orthogonality), we can choose a phase difference that flips by $\pi$ at the median $e^{\ast}$ of $c(e)$, where $e^{\ast}$ satisfies 
\begin{align}
\textstyle{\int}_{-\infty}^{e^{\ast}} c(e)\,de = \textstyle{\int}_{e^{\ast}}^{\infty} c(e)\,de = \frac{1}{2} \textstyle{\int}_{-\infty}^{\infty} c(e)\,de.
\end{align}
By choosing $D(e)=0$ for $e \leqslant e^{\ast}$ and $D(e)=\pi$ for $e>e^{\ast}$, the positive and negative contributions cancel out in the integral. 
\section{Quantum estimation and the best quantum estimator}
Parameter estimation is a pivotal task throughout science and technology. In the quantum domain, the theory of quantum metrology is an important area of research with applications in both fundamental quantum science and applied quantum technologies. Here, we briefly review the quantum estimation theory relevant for our quantum estimation goal in the QLMMs. 

Quantum estimation theory establishes a fundamental precision limit through the quantum Cram\'{e}r-Rao bound, where the mean squared error of estimating a parameter $x$ in the density matrix $\varrho(x)$ is lower bounded by the inverse of the quantum Fisher information (QFI) \cite{Helstrom76,Holevo,Paris, Caves,GLM2004}:
\begin{align}
(\delta x)^2 \geqslant 1/\mathpzc{F}_{x}^{(Q)}.
\end{align}
Here $\mathpzc{F}_{x}^{(Q)}$ is the QFI and is given by 
\begin{align}
\mathpzc{F}_{x}^{(Q)}=\mathrm{Tr}[\varrho(x) L_{x}^2],
\end{align}
where $L_x$, the SLD (SLD), is the solution of the Sylvester (Lyapunov) equation
 \begin{align}
\partial_x \varrho(x) = (L_x \varrho(x) + \varrho(x) L_x)/2,
 \end{align}
 which can be obtained by expanding both sides in the eigenbasis of $\varrho(x)$.
 The integral form of the solution for full-rank density matrices is given by
 \begin{align}
 L_x= 2 \textstyle{\int_0^{\infty}} ds \, e^{-s \varrho(x)} \partial_x\varrho(x) e^{-s \varrho(x)}.
 \end{align}
\textit{Best quantum estimator.---}The best quantum estimator for which the Cam\'{e}r-Rao bound is saturated is given by \cite{Paris}
\begin{align}
O_{x}= x \mathbbmss{I}+ \big(\mathpzc{F}_{x}^{(Q)}\big)^{-1} L_x.
\end{align}
However, because this operator generally depends on the unknown parameter, the quantum estimation task is performed in a two-step process: First the best measurement basis is obtained by finding the eigenvectors of the SLD. By performing measurements in this basis the probabilities of possible outcomes are obtained. Next, the maximum likelihood is used to estimate the unknown parameter from the obtained probabilities. If the eigenbasis of $L_x$ are also parameter dependent, adaptive Bayesian algorithms are used \cite{adaptive-Markovian, adaptiveBayesian}. 

Metrological scenarios in which the unknown parameter appears in the generator of the dynamics are among the most widely studied fundamental frameworks, as they aim to relate the precision directly to the properties of the underlying dynamics. This has been studied both in the closed and open system dynamics \cite{dissipativeCRB}. 

For pure quantum states $\varrho(x)=|\phi (x)\rangle\langle\phi (x) |$, the SLD and the QFI are obtained as $L_x=2 \partial_x \varrho(x)$ and 
\begin{align}
\mathpzc{F}^{(\mathrm{Q})} &= 4\big(\langle \partial_x \phi (x)| \partial_x \phi (x) \rangle - |\langle \partial_x \phi (x)| \phi (x) \rangle |^2\big).
\end{align}
In a unitary metrological scenario, $|\phi (x) \rangle= V(x) |\phi_0 \rangle$, in which the unknown parameter appears in $V(x)$, it is shown that the QFI becomes equivalent to
\begin{align}
\mathpzc{F}^{(\mathrm{Q})} &= 4 (\langle G^{\dag}G \rangle_{\phi (x)} - |\langle G \rangle_{\phi (x)}| ^2),
\end{align}
where $G= (\partial_x {V}) V^{\dag}$ is the generator of the changes of the state with respect to variation of $x$, i.e., $\partial_{x}|\phi (x)\rangle= G |\phi (x)\rangle$, and the averages are evaluated with respect to the final state $|\phi (x)\rangle$.

In an open-system scenario or when part of the system is inaccessible, the accessible quantum state is in general a mixed state $\varrho(x)=\sum_i q_i(x) \rho_i(x)$. In such cases, it is known from the extended convexity of the QFI that it is upper bounded by the sum of the average of the QFI in each state $\rho_i$ and the classical Fisher information (CFI) related to the probability distribution $\{q_i(x)\}$ \cite{convexity}:
\begin{align}
\mathpzc{F}^{(\mathrm{Q})}(\varrho) \leqslant \textstyle{\sum}_i q_i(x) \mathpzc{F}^{(\mathrm{Q})}(\rho_i) + \mathpzc{F}^{(\mathrm{C})}(\{q_i(x)\}),
\label{extended-convexity}
\end{align}
where $\mathpzc{F}^{(\mathrm{Q})}(\rho_i)$ is the QFI for estimating $x$ when the state is $\rho_i(x)$ and $\mathpzc{F}^{(\mathrm{C})}\{q_i(x)\} = \sum_i q_i(x) (\partial_x \ln q_i(x))^2$ is the CFI for estimating $x$ in probability distribution $\{q_i(x)\}$.

\section{Details of the calculation of the QFI for the total system in the QLMM}
We assume that $\{|e\rangle\}$ denotes the continuous position basis and $\bm{P}$ acts in this continuous space, i.e., 
\begin{align}
\bm{P} = -i \partial_e
\label{momentum}
\end{align}
where $\partial_e$ is the derivative with respect to $e$. Considering that $|\phi\rangle =\int_{-\infty}^{\infty} de \, e^{i \omega(e)} \sqrt{p_{E}(e)} \, |e\rangle$, we can explicitly calculate the QFI. To do so we note that
\begin{align}
\langle \phi | \bm{P} |\phi \rangle &=\textstyle{ \int_{-\infty}^{\infty}}~ \phi^{\ast}(e) \big( \bm{P} \phi(e) \big) de \nonumber\\
&= \textstyle{\int_{-\infty}^{\infty}}~ \sqrt{p_{E}(e)} \, e^{-i \omega(e)} \big( \partial_e \omega (e) \sqrt{p_{E}(e)} - i \frac{\partial_e p_{E}(e)}{2\sqrt{p_{E}(e)}} \big) e^{i \omega(e)} \, de \nonumber\\
&= \textstyle{\int_{-\infty}^{\infty}}~ p_{E}(e) \, \partial_e \omega (e) \, de - \frac{i}{2} \textstyle{\int_{-\infty}^{\infty}}~ \partial_e p_{E}(e) \, de.
\end{align}
Assuming the boundary conditions $p_{E}(e) \to 0$ as $e \to \pm \infty$, the integral $\int_{-\infty}^{\infty} \partial_e p_{E}(e) \, de = 0$. Hence
\begin{align}
\langle \phi | \bm{P} |\phi \rangle = \textstyle{\int_{-\infty}^{\infty}}~p_{E}(e) \, \partial_e \omega (e) \, de.
\end{align}
To obtain $\langle \phi | \bm{P}^2 |\phi \rangle =\textstyle{\int_{-\infty}^{\infty}} |\bm{P} \phi(e)|^2 \, \mathrm{d}e$, we first note that
\begin{align}
|\bm{P} \phi(e)|^2 &= \big| \big( \partial_e \omega (e) \sqrt{p_{E}(e)} - i \frac{\partial_e p_{E}(e)}{2\sqrt{p_{E}(e)}} \big) e^{i \omega(e)} \big|^2 \nonumber\\
&= p_{E}(e) \big(\partial_e \omega (e)\big)^2 + \frac{\big(\partial_e p_{E}(e)\big)^2}{4 p_{E}(e)}.
\end{align}
Hence we find that 
\begin{align}
\langle \phi | \bm{P}^2 |\phi \rangle =\textstyle{\int_{-\infty}^{\infty}} p_{E}(e) \big(\partial_e \omega (e)\big)^2 \, de + \frac{1}{4} \textstyle{\int_{-\infty}^{\infty}} \frac{[\partial_e p_{E}(e)]^2}{p_{E}(e)} \,de.
\end{align}
It follows from these relations that $\Delta_{\phi}^2 \bm{P}$ is given by
\begin{align}
\Delta_{\phi}^2 \bm{P} &= \frac{1}{4} \textstyle{\int_{-\infty}^{\infty}} \frac{(\partial_e p_{E}(e))^2}{p_{E}(e)} \,de + \int_{-\infty}^{\infty} p_{E}(e) \big(\partial_e \omega (e)\big)^2 \,de - \big( \int_{-\infty}^{\infty} p_{E}(e) \, \partial_e \omega (e) \,de \big)^2.
\end{align}
From this we can obtain the QFI as
\begin{align}
\mathpzc{F}^{(\mathrm{Q})}&= \mathpzc{F}^{(\mathrm{C})}+ 4 X^2\,\mathrm{Var}_{E}\big(\partial_e \omega (e)\big).
\label{QFI-QMM-SI}
\end{align}
Here $\mathpzc{F}^{(\mathrm{C})}= \int du \int dy \; p(u,y) \big( \frac{\partial}{\partial b} \ln p(u,y) \big)^2 = X^2 \textstyle{\int_{-\infty}^{\infty}} de \, \frac{(\partial_e p_{E}(e))^2}{p_{E}(e)}$, where we have used the fact that 
$\frac{\partial}{\partial b} \ln p(u,y) = \frac{\partial}{\partial b} \ln p_{E}(e(u,y)) =-X \, \frac{\partial_e p_{E}(e(u,y))}{p_{E}(e(u,y))}$ and $\mathrm{Var}_{E}(\circ)$ is the variance of the variable $\circ$ with respect to the classical probability distribution $p_{E}(e)$,
\begin{align}
\mathrm{Var}_{E}(\partial_e \omega (e))=\textstyle{ \int_{-\infty}^{\infty}} p_{E}(e) \big(\partial_e \omega (e)\big)^2 \,de - \big(\textstyle{ \int_{-\infty}^{\infty}} p_{E}(e) \, \partial_e \omega (e) \,de \big)^2.
\end{align}
Thus, compared with the classical case, in the quantum regime, we can estimate the unknown parameter $b$ with higher accuracy if we introduce a parameter-dependent phase in the associated quantum state. As is seen in Eq.~\eqref{QFI-QMM-SI}, in the QFI there is an additional term compared to the CFI, which is related to the parameter-dependent phase in the assigned quantum state $|\phi\rangle$ to the classical probability distribution $p_{E}(e)$.

\section{Details of the calculation of the QFI for the $M$-copy systems}

We consider a single control subsystem on the Hilbert space $\mathcal{H}_U$ and $M$ target subsystems on the Hilbert space $\mathcal{H}_E^{\otimes M}$ in a joint state $|\psi\rangle \otimes |\phi_M\rangle$, so that after applying $V$ operation $M$ times we obtain
\begin{align}
|\widetilde{\Psi}_M\rangle = e^{-i \bm{S}_b \otimes \bm{P}_1} \cdots e^{-i \bm{S}_b \otimes \bm{P}_M}  \,|\psi\rangle \otimes |\phi_M\rangle.
\label{eqpsi-SI}
\end{align}
Here $|\phi_M\rangle$ is either $|\phi\rangle^{\otimes M}$ or an entangled state, and $|\phi\rangle=\sum_e e^{i\omega(e)}\sqrt{p_E(e)}|e\rangle$. Since $\bm P_k$ acts only on $E_k$ and $\bm S_b$ commutes with all $\bm P_k$,
\begin{align}
[ e^{-i \bm{S}_b \otimes \bm{P}_k}, e^{-i \bm{S}_b \otimes \bm{P}_l}] = 0 \quad \forall k,l,
\end{align}
so Eq.~\eqref{eqpsi-SI} can be written as
\begin{align}
|\widetilde{\Psi}_M\rangle = e^{-i X b\, \bm{P}_{\mathrm{tot}}}\, e^{-i Z\bm{U}\otimes \bm{P}_{\mathrm{tot}}}\, |\psi\rangle \otimes |\phi_M\rangle,
\end{align}
with $\bm P_{\mathrm{tot}}=\textstyle\sum_{i=1}^M \bm P_i$ and hence $\partial_b|\widetilde{\Psi}_M\rangle = -iX\,\bm{P}_{\mathrm{tot}}|\widetilde{\Psi}_M\rangle$. Using the pure-state QFI, and $[e^{-iZ\bm U\otimes\bm P_{\mathrm{tot}}},\bm P_{\mathrm{tot}}]=0$,
\begin{align}
\mathpzc{F}^{(\mathrm{Q})}_M = 4X^2\Big(\langle \phi_M | \bm{P}_{\mathrm{tot}}^2 |\phi_M\rangle - \langle \phi_M | \bm{P}_{\mathrm{tot}} |\phi_M\rangle^2\Big) = 4X^2\,\Delta^2_{\phi_M}\bm{P}_{\mathrm{tot}}.
\label{QFI-Mcopy}
\end{align}
Expanding the variance gives
\begin{align}
\Delta^2_{\phi_M}\bm{P}_{\mathrm{tot}} =\textstyle{ \sum_{i=1}^{M}}\Delta^2_{\phi_M}\bm{P}_{i} + \textstyle{\sum_{i\neq j}}\mathrm{Cov}_{\phi_M}(\bm{P}_{i},\bm{P}_{j}),
\label{VarPtot}
\end{align}
with $\mathrm{Cov}_{\phi_M}(\bm{P}_{i},\bm{P}_{j})=\langle \bm{P}_{i}\bm{P}_{j}\rangle-\langle \bm{P}_{i}\rangle\langle \bm{P}_{j}\rangle$. We consider three cases with three different initial states for $|\phi_M \rangle$.

\textit{Separable copies.---}For $|\phi_M\rangle=|\phi\rangle^{\otimes M}$ all covariances vanish and each local variance is $\Delta^2_\phi\bm P$, so
\begin{align}
\mathpzc{F}^{(\mathrm{Q})}_M=4MX^2\Delta^2_\phi\bm{P},
\end{align}
which manifests a shot-noise scaling.

\textit{Entangled state in the momentum basis.---}Let $|\phi_M\rangle=|\phi^g_M\rangle: =\int dk\, g(k)\,|k\rangle^{\otimes M}$, with $g(k)=\langle k|\phi\rangle$ and $\int dk\,|g(k)|^2=1$. Since $\bm P_i|k\rangle^{\otimes M}=k\,|k\rangle^{\otimes M}$ for every $i$, we have $\bm P_{\mathrm{tot}}|k\rangle^{\otimes M}=Mk\,|k\rangle^{\otimes M}$, so $|\phi^g_M\rangle$ is a superposition of eigenstates of $\bm P_{\mathrm{tot}}$ and
\begin{align}
\langle \bm P_{\mathrm{tot}}\rangle &= M\!\int dk\,k\,|g(k)|^2, \\
\langle \bm P_{\mathrm{tot}}^2\rangle &= M^2\!\int dk\,k^2|g(k)|^2,
\end{align}
which gives
\begin{align}
\Delta^2_{\phi^g_M}\bm P_{\mathrm{tot}}=M^2\,\mathrm{Var}_g(k)=M^2\,\Delta^2_{\phi^{g}_1}\bm P,
\end{align}
and hence
\begin{align}
\mathpzc{F}^{(\mathrm{Q})}_M=4X^2M^2\,\mathrm{Var}_g(k).
\end{align}
The covariance term in Eq.~\eqref{VarPtot} equals $M(M-1)\mathrm{Var}_g(k)$, which is what produces the Heisenberg scaling.

\textit{Entangled state in the position basis.---}For the state $\int de\,e^{i\omega(e)}\sqrt{p_E(e)}\,|e\rangle^{\otimes M}$, the operator $\bm P_{\mathrm{tot}}$ generates a common translation of all $e_i$, and the state is effectively a single-copy wavefunction in the common coordinate $e$. Therefore
\begin{align}
\Delta^2_{\phi_M}\bm{P}_{\mathrm{tot}}=\tfrac14\textstyle{\int} \frac{(\partial_e p_{E}(e))^2}{p_{E}(e)}\,de+\mathrm{Var}_{E}\big(\partial_e\omega(e)\big),
\end{align}
which is independent of $M$, and the QFI equals the single-copy value in Eq.~\eqref{QFI-QMM-SI}.

\section{Extension of the QLMM to multiple variable case}
In the LMMs, the result of an observation $y_i$ is modeled to be related linearly with some fixed effects $b_j$s and some random effects $u_k$s such that
\begin{align}
y^{\alpha} = \textstyle{\sum_{\beta} X^{\alpha}_{\beta}\, b^{\beta}+ \sum_{\gamma} Z^{\alpha}_{\gamma}\, u^{\gamma} + e^{\alpha}}.
\end{align}
Here $y^{\alpha}$s form the phenotype vector and are the result of a measurement on an individual, $\alpha$ indexes the individual observation 
($\alpha = 1, \dots, n$), parameters $b^{\beta}$s are fixed but unknown and $u^{\gamma}$s are correlated random variables that share a known joint probability distribution $p(\{u^{\gamma}\})$. Hence $\beta$ indexes the fixed-effects parameters ($ \beta= 1, \dots, p$), and $\gamma$ indexes the random effects ($\gamma = 1, \dots, q$). The residual errors $e^{\alpha}$ related to each observation are independent random variables with known, identical probability distributions $p(e)$.

\begin{figure}[tp]
\includegraphics[width=0.7\linewidth]{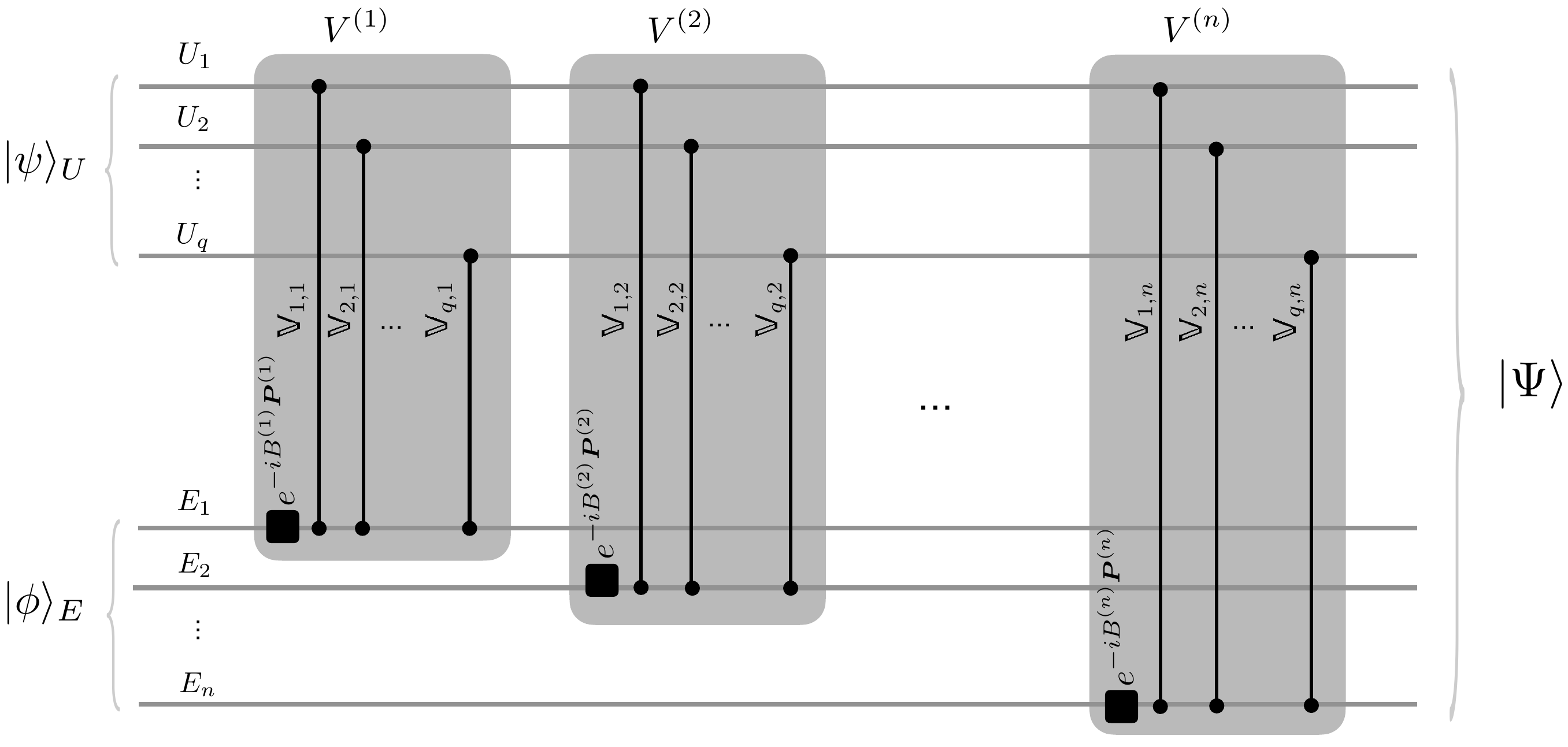}
\caption{QLMM circuit for multiple fixed and multiple random effects.}
\label{QLMM_fig_multi_variables}
\end{figure}

Hence the total Hilbert space is $\mathcal{H}_{U}^{\otimes q} \otimes \mathcal{H}_{E}^{\otimes n}$. The observable assigned to each variable is defined such that its eigenvalues are the possible values of the random variable. For example to the residual random variable $e^{\alpha}$ we assign an observable 
 $\bm{E}=\sum_e e |e\rangle\langle e|$, where the eigenvalues $e$ are possible values of random variables $e^{\alpha}$ $\forall \alpha$. The vectors $\{|e \rangle\}$ form a complete basis, where each vector $|e\rangle$ is assigned to an eigenvalue $e$. Because, in LMM, it is assumed that residual errors are independent and identically distributed (iid) all $\bm{E}^{(\alpha)}$ are equal and the superscript $\alpha$ only shows that the operator is assigned to which variable. 
 
 Similarly, we assign an observable $\bm{U}= \sum_k u_k |u_k\rangle\langle u_k|$ to each random effect $u^{\gamma}$. Although $u^{\gamma}$s are not independent, but because they are also identically distributed all $\bm{U}^{(\gamma)}$s are also equal and the superscript $\gamma$ indicates that the operator is assigned to which random effect. We also assign an observable to each variable $\bm{Y}^{\alpha}$ such that 
  \begin{align}
\bm{Y}^{(\alpha)} = \textstyle{\sum_{\beta} X^{\alpha}_{\beta} \, b^{\beta} \, \mathbbmss{I} + \sum_{\gamma} Z^{\alpha}_{\gamma} \, \bm{U}^{(\gamma)} \otimes \mathbbmss{I}_{E}+ \mathbbmss{I}_{U} \otimes \bm{E}^{(\alpha)}},
\label{operator-LMM-SI}
\end{align}
 where $\bm{U}^{(\gamma)}$ acts on subsystem $U_{\gamma}$. Similarly $\bm{E}^{(\alpha)}$ act on subsystem $E_{\alpha}$. It should be noted that $\bm{Y}^{(\alpha)}$ acts on the joint total Hilbert space. 
 We define operator 
 \begin{align}
 \bm{S}_b^{(\alpha)}:=\textstyle{\sum_{\beta} X^{\alpha}_{\beta} \, b^{\beta} \, \mathbbmss{I} + \sum_{\gamma} Z^{\alpha}_{\gamma} \, \bm{U}^{(\gamma)}},
 \label{S_alpha_SI}
 \end{align}
 which acts on the subset $\mathfrak{U}^{\{\alpha\}}$ of subsystems $U$ given by
 \begin{align}
 \mathfrak{U}^{\{\alpha\}}:=\{U_{\gamma}  | Z^{\alpha}_{\gamma}\neq 0 \}.
 \end{align} 
 Based on this, we also define the unitary 
  \begin{align}
V^{(\alpha)}=e^{-i \bm{S}_b^{(\alpha)}\otimes \bm{P}^{(\alpha)}},
 \end{align}
 which is the controlled-translation operator acts on the set $\mathfrak{U}^{\{\alpha\}}$ as the control subsystem and on $E_{\alpha}$ as the target system. 
 Since all the operators $\bm{U}^{(\gamma)}$ commute with each other, i.e., $[\bm{U}^{(\gamma)}, \bm{U}^{(\gamma')}]=0$, we can decompose $V^{(\alpha)}$ as multiplication of unitary operators, each with a different single control system while acting on a common target system:
\begin{align}
V^{(\alpha)}=e^{-i \bm{S}_b^{(\alpha)}\otimes \bm{P}^{(\alpha)}}= e^{-i B^{\alpha} \bm{P}^{(\alpha)}} \Pi_{\gamma} \mathbbmss{V}_{\gamma, \alpha}\,,
\end{align}
where 
\begin{align}
B^{\alpha}:=\textstyle{\sum_{\beta}} X^{\alpha}_{\beta} \, b^{\beta}
\label{constantB}
\end{align}
is a constant, and $e^{-i B \bm{P}^{(\alpha)}}$ is a shift gate. Furthermore, each gate 
\begin{align}
\mathbbmss{V}_{\gamma, \alpha}= e^{-i Z^{\alpha}_{\gamma} \, \bm{U}^{(\gamma)}\otimes \bm{P}^{(\alpha)}},
\label{mathbbmssV}
\end{align}
is applied on the $\gamma$th subsystem on Hilbert space $\mathcal{H}_U^{\otimes q}$ as the control system and on the $\alpha$th subsystem on Hilbert space $\mathcal{H}_E^{\otimes n}$ as the target system. 

The joint probability distribution in a multivariable quantum mixed model is then obtained by applying the unitary gate $V= \Pi_{\alpha} V^{(\alpha)}$ on the initial quantum state $|\Psi_0\rangle$ which is a product state between subsystems $U$ and $E$, i.e., $|\Psi_0\rangle= |\psi\rangle_{U} \otimes |\phi\rangle_E$ using the quantum circuit in Fig.~\ref{QLMM_fig_multi_variables}. In a multivariable model we assign the following states to each subsystem
\begin{align}
|\psi\rangle_{U}= \textstyle{\sum}_{u^{(1)}, u^{(2)}, \dots, u^{(q)}}~e^{i \theta(u^{(1)}, u^{(2)}, \dots, u^{(q)})}~\sqrt{p(u^{(1)}, u^{(2)}, \dots, u^{(q)})} ~|u^{(1)}, u^{(2)}, \dots, u^{(q)}\rangle,
\end{align}
and 
\begin{align}
|\Phi\rangle_{E}= |\phi\rangle^{\otimes n} =\big(\textstyle{\sum}_{e}~e^{i \omega(e)}~\sqrt{p(e)} ~|e\rangle \big)^{\otimes n}.
\end{align}
Thus,
\begin{align}
|\Psi\rangle= \Pi_{\alpha} V^{(\alpha)} |\Psi_0\rangle .
\end{align}
\\
\textit{Remark: Nonlinear extension of multivariable case.---}Extension to nonlinear case is as straightforward as the single-variable case (see the main text). It is sufficient that we change $\bm{S}_b^{(\alpha)}$ to $f(\bm{S}_b^{(\alpha)})$. Again since $\bm{U}^{(\gamma)}$ commute with each other any function of them also commutes: $[f(\bm{S}_b^{(\alpha)}), f(\bm{S}_b^{(\alpha')})]=0$.

\subsection{Multiparameter quantum estimation in the QLMM}
In a multiparameter estimation problem \cite{MultiPara-estimation-1,MultiPara-estimation-2,Akhtar}, the Cram\'{e}r-Rao inequality is generalized to 
\begin{align}
\bm{C} \succeq \bm{F}^{-1},
\end{align}
where $A \succeq B$ means that $A-B$ is a positive matrix. Here $\bm{C}$ is the covariance matrix of the estimation errors, i.e., $\bm{C}_{\beta \beta'}= \mathrm{Cov}(\delta b^{\beta}, \delta b^{\beta'})$, and $\bm{F}$ is the QFI matrix defined as
\begin{align}
\bm{F}_{\beta \beta'}=\frac{1}{2} \mathrm{Tr}[ \varrho \, \{L_\beta, L_{\beta'}\} ],
\end{align}
where $\varrho$ is the density matrix within which the parameters are encoded and $L_\beta$ is the SLD related to $\partial_\beta \varrho$ .

For the case of the multivariable QLMM, to estimate each variable $b^{\beta}$, we note that the pertinent generator for changes in the state with respect to $b^{\beta}$ is obtained as $G_{\beta}=-i \sum_{\alpha} X^{\alpha}_{\beta} \bm{P}^{(\alpha)}$. Here we have used the fact that $[V^{(\alpha)}, V^{(\alpha')}]=0$. Using the expression for the QFI of pure states we obtain 
\begin{align}
\bm{F}_{\beta \beta'}=4 ( \langle G_\beta^{\dag} G_{\beta'} \rangle_{\phi^{\otimes n}} - \langle G_\beta^{\dag} \rangle_{\phi^{\otimes n}} \langle G_{\beta'} \rangle_{\phi^{\otimes n}}), 
\end{align}
or more explicitly
\begin{align}
\bm{F}_{\beta \beta'} &= 4 \textstyle{\sum}_{\alpha, \alpha'} X^\alpha_\beta X^{\alpha'}_{\beta'} \big( \langle \Psi_0 | \bm{P}^{(\alpha)} \bm{P}^{(\alpha')} | \Psi_0 \rangle - \langle \Psi_0 | \bm{P}^{(\alpha)} | \Psi_0 \rangle \langle \Psi_0 | \bm{P}^{(\alpha')} | \Psi_0 \rangle \big)\\
&= 4 \textstyle{\sum}_{\alpha}  X^\alpha_\beta X^\alpha_{\beta'} \big( \langle \phi | \bm{P}^{(\alpha)^2} | \phi \rangle - \langle \phi | \bm{P}^{(\alpha)} | \phi \rangle^2 \big).
\end{align}
\subsection{Quantum prediction of multiple observables in the QLMM}
In contrast to multiparameter estimation, where all unknown parameters must be estimated simultaneously with the highest possible precision from the same state, prediction involves no such constraint. We perform prediction after the parameters have been estimated. Substituting the estimated parameters $b^{\beta}$ into the state, the state is (approximately) known, so identical copies can be prepared at will and a separate copy (or several copies) can be used to predict each $\bm{U}^{(\gamma)}$. This is indeed necessary, since the optimal predictors $O^{\ast(\gamma)}_E$ for different $\gamma$ are in general non-commuting and cannot be measured jointly on a single copy. Each prediction task is therefore independent of the others, and the multivariable problem reduces to $q$ single-variable one, each requiring a generally global measurement on $\mathcal{H}_E^{\otimes n}$. In describing the prediction task we neglect the effect of the estimation error in $b^{\beta}$ on the prediction accuracy.

In this case, the optimal operator is the solution of the Sylvester equation $K^{(\gamma)}_U = (O_E \varrho_E+\varrho_{E} O_E)/2$, where 
\begin{align}
\label{sigma_B-SI-multi}
K^{(\gamma)}_U  := \mathrm{Tr}_{U}[\bm{U}^{(\gamma)} |\Psi\rangle\langle \Psi|].
\end{align}

This gives the optimal quantum predictor $O^{\ast(\gamma)}_{E}$ as 
\begin{align}
O^{\ast(\gamma)}_{E}= 2 \textstyle{\sum_{m,n}} \frac{\langle \lambda^{E}_m | K^{(\gamma)}_U  | \lambda^{E}_n\rangle}{\lambda^{E}_m+ \lambda^{E}_n} |\lambda^{E}_m\rangle \langle \lambda^{E}_n|,
\label{BQP-SI}
\end{align}
where $\varrho_{E}= \mathrm{Tr}_{U}[|\Psi\rangle\langle \Psi|]$ with spectral decomposition as 
$\sum_i \lambda^{E}_i |\lambda^{E}_i\rangle\langle \lambda^{E}_i|$. Equivalently, $O^{\ast(\gamma)}_{E}$ can be rewritten as
\begin{align}
O_{E}^{\ast (\gamma)}= 2 \textstyle{\int_0^{\infty}} ds \, e^{-s \varrho_{E}} \, K^{(\gamma)}_U \, e^{-s \varrho_{E}},
\label{BQP-SI-integ}
\end{align}
and the optimal mean squared error is
\begin{align}
\epsilon^{(\mathrm{Q})} 
&=\mathrm{Tr}[{\bm{U}^{(\gamma)}}^2 \varrho_{U}] -2 \textstyle{\sum_{mn}}\frac{|\langle \lambda^{E}_m| {K^{(\gamma)}_U }|\lambda^{E}_n\rangle|^2}{\lambda^{E}_m+\lambda^{E}_n} .
\end{align}


\subsection{Details of Example II: Gaussian probabilities with probability-dependent phases}
We illustrate the prediction and estimation properties of the quantum mixed model by considering Gaussian random effects and residual errors. We assume that the random effect and residual error are independent Gaussian
random variables,
\begin{align}
p_U(u)&=\frac{1}{\sqrt{2\pi\tau^2}} \exp\big(-\frac{u^2}{2\tau^2}\big),
\label{gaussian-pu}\\
p_E(e)&=\frac{1}{\sqrt{2\pi\sigma^2}} \exp\big(-\frac{e^2}{2\sigma^2}\big),
\label{gaussian-pe}
\end{align}
where $\tau^2$ and $\sigma^2$ denote the variances of the random effect and
residual error, respectively. Furthermore, in the initial state $|\psi\rangle_U$ we take $\theta(u)=0$. We choose the phase of the initial quantum state to be a function of the residual-error probability density,
\begin{align}
\omega(e)=\kappa\ln\big(\frac{p_E(e)}{p_E(0)}\big)=-\frac{\kappa e^2}{2\sigma^2},
\label{gaussian-probability-phase-direct}
\end{align}
where $\kappa$ is a real parameter. The initial state of subsystem $E$ is, therefore,
\begin{align}
|\phi\rangle_E =\textstyle{\int}_{-\infty}^{\infty}de\, (2\pi\sigma^2)^{-1/4} \exp\big[ -\frac{e^2}{4\sigma^2} -i\frac{\kappa e^2}{2\sigma^2}\big]|e\rangle_E.
\label{phi-p-depend-phase}
\end{align}

We can also find 
\begin{align}
|\tilde{\phi}(u)\rangle_E=\textstyle{\int}_{-\infty}^{\infty}dy\,\xi_E(y)|y\rangle_E,
\end{align}
where the probability amplitude $\xi_E(y):= \langle y|\tilde{\phi}(u)\rangle_E$ is obtained as
\begin{align}
\xi_E(y) = (2\pi\sigma^2)^{-1/4}\exp\big[-\frac{(1+2 i \kappa)(y-Xb-Zu)^2}{4\sigma^2}\big].
\label{prob-amplitude-xi}
\end{align}

\subsubsection{Optimal quantum predictor for Gaussian probabilities with $\omega(e)=\kappa\ln\big(\frac{p_E(e)}{p_E(0)}\big)$}
The optimal predictor satisfies Eq.~\eqref{SLD-eq=Prediction} in which

\begin{align}
\varrho_E &=\textstyle{\int}_{-\infty}^{\infty}du\, p_U(u)|\tilde{\phi}(u)\rangle \langle\tilde{\phi}(u)|,\\
K_E &=\textstyle{\int}_{-\infty}^{\infty}du\, u\,p_U(u)|\tilde{\phi}(u)\rangle \langle\tilde{\phi}(u)|.
\label{K_E-SI}
\end{align}

We define the elements of these operators in the $\{|y\rangle_{E}\}$ basis as 
$\varrho_E(y,y'): =\langle y|\varrho_E|y' \rangle$
and
$K_E(y,y'): =\langle y|K_E|y'\rangle$,
which are obtained as
\begin{align}
\varrho_E(y,y') &=\textstyle{\int}_{-\infty}^{\infty}du\,p_U(u)\xi_E(y)\xi_E^{\ast}(y'),
\label{Gaussian-rho_E}
\\
K_E(y,y') &=\textstyle{\int}_{-\infty}^{\infty}du\,u\,p_U(u)\xi_E(y)\xi_E^{\ast}(y').
\label{gaussian-K_E}
\end{align}

Substituting Eq.~\eqref{prob-amplitude-xi} into these integrals and performing the Gaussian integration over $u$, we obtain
\begin{align}
\varrho_E(y,y') =\frac{1}{\sqrt{2\pi(\sigma^2+Z^2\tau^2)}} \exp\big[-\frac{(y+y'-2Xb)^2} {8(\sigma^2+Z^2\tau^2)} -\frac{(y-y')^2}{8\sigma^2} -\frac{\kappa^2 Z^2\tau^2(y-y')^2}{2\sigma^2(\sigma^2+Z^2\tau^2)} -i\frac{\kappa(y-y')(y+y'-2Xb)}{2(\sigma^2+Z^2\tau^2)}\big].
\label{gaussian-rho-kernel-direct}
\end{align}
Similarly, the Gaussian integration in the expression for $K_E(y,y')$ yields
\begin{align}
K_E(y,y')= \frac{Z\tau^2}{\sigma^2+Z^2\tau^2} \big[\frac{y+y'-2Xb}{2} +i\kappa(y-y')\big] \varrho_E(y,y').
\label{gaussian-K-rho-relation-direct}
\end{align}

We now make an ansatz, assuming that the optimal predictor is in the form of a linear combination of the accessible position and momentum observables as
\begin{align}
O_E^{\ast}=\alpha\big(\bm E-Xb\mathbbmss I_E\big)+\beta\bm{P},
\label{gaussian-linear-ansatz-direct}
\end{align}
and determine the coefficients $\alpha$ and $\beta$ to satisfy the Sylvester equation. Using
$\bm E|y\rangle_E=y|y\rangle_E$
and
$\bm{P}=-i\partial_y$,
the position representation of the ansatz operator becomes
\begin{align}
&\frac{1}{2} \langle y| (O_E^{\ast}\varrho_E+\varrho_E O_E^{\ast}) |y'\rangle =\frac{\alpha}{2}(y+y'-2Xb)\varrho_E(y,y')-\frac{i\beta}{2}\big(\frac{\partial}{\partial y} -\frac{\partial}{\partial y'}\big)\varrho_E(y,y').
\label{gaussian-sylvester-kernel-direct}
\end{align}

Differentiating Eq.~\eqref{gaussian-rho-kernel-direct}, we find
\begin{align}
&-\frac{i}{2}\big(\frac{\partial}{\partial y}-\frac{\partial}{\partial y'}\big)\varrho_E(y,y') =
\big[-\frac{\kappa(y+y'-2Xb)}{2(\sigma^2+Z^2\tau^2)}+i(y-y')\big(\frac{1}{4\sigma^2}+\frac{\kappa^2Z^2\tau^2}{\sigma^2(\sigma^2+Z^2\tau^2)}\big)
\big]\varrho_E(y,y').
\label{gaussian-kernel-derivative-direct}
\end{align}
Substitution into Eq.~\eqref{gaussian-sylvester-kernel-direct} yields
\begin{align}
&\frac{1}{2}\langle y|O_E^{\ast}\varrho_E+\varrho_E O_E^{\ast}|y'\rangle = \big[ \frac{\alpha}{2}(y+y'-2Xb) -\frac{\beta\kappa(y+y'-2Xb)}{2(\sigma^2+Z^2\tau^2)} +i\beta(y-y')\big(\frac{1}{4\sigma^2}+\frac{\kappa^2Z^2\tau^2}{\sigma^2(\sigma^2+Z^2\tau^2)}\big)\big]\varrho_E(y,y').
\label{gaussian-sylvester-left-direct}
\end{align}

Comparing this expression with the left-hand side of the Sylvester equation, given by Eq.~\eqref{gaussian-K-rho-relation-direct}, we obtain
\begin{align}
\alpha-\frac{\beta\kappa}{\sigma^2+Z^2\tau^2}&=\frac{Z\tau^2}{\sigma^2+Z^2\tau^2},
\label{gaussian_alpha-eq-direct}\\
\beta\big(\frac{1}{4\sigma^2}+\frac{\kappa^2Z^2\tau^2}{\sigma^2(\sigma^2+Z^2\tau^2)}\big)&=\frac{\kappa Z\tau^2}{\sigma^2+Z^2\tau^2}.
\label{gaussian-beta-equation-direct}
\end{align}

Solving these equations yields
\begin{align}
\alpha&=\frac{Z\tau^2(1+4\kappa^2)}{\sigma^2+Z^2\tau^2(1+4\kappa^2)},\label{gaussian-alpha-direct}\\\beta&=\frac{4\kappa Z\tau^2\sigma^2}{\sigma^2+Z^2\tau^2(1+4\kappa^2)}.
\label{gaussian-beta-direct}
\end{align}
Therefore, the optimal quantum predictor is
\begin{align}
O_E^{\ast}=\frac{Z\tau^2(1+4\kappa^2)}{\sigma^2+Z^2\tau^2(1+4\kappa^2)} \big(\bm E-Xb\mathbbmss I_E\big)+ \frac{4\kappa Z\tau^2\sigma^2}{\sigma^2+Z^2\tau^2(1+4\kappa^2)} \bm{P}.
\label{gaussian-optimal-predictor-direct}
\end{align}

We can also obtain the optimal quantum prediction error from Eq.~\eqref{MSE-SI} as
\begin{align}
\epsilon^{(\mathrm{Q})}=\langle U^2\rangle-\operatorname{Tr}[K_EO_E^{\ast}]= \tau^2-\operatorname{Tr}[K_EO_E^{\ast}].
\label{Gaussian-MSE-SI}
\end{align}
Using the definition of $K_E$, we obtain
\begin{align}
\operatorname{Tr}[K_EO_E^{\ast}]=\textstyle{\int}_{-\infty}^{\infty}du\,u\,p_U(u)\langle\tilde{\phi}(u)|O_E^{\ast}|\tilde{\phi}(u)\rangle.
\end{align}
For the conditional state in Eq.~\eqref{prob-amplitude-xi}, the expectation values of the position and momentum observables are
\begin{align}
\langle\tilde{\phi}(u)|\big(\bm E-Xb\mathbbmss I_E\big)|\tilde{\phi}(u)\rangle&=Zu,\\\langle\tilde{\phi}(u)|\bm{P}|\tilde{\phi}(u)\rangle
&=0.
\end{align}
It follows that
\begin{align}
\operatorname{Tr}[K_EO_E^{\ast}]
&=\alpha Z\textstyle{\int}_{-\infty}^{\infty}du\,u^2p_U(u)\nonumber\\
&=\alpha Z\tau^2\nonumber\\
&=\frac{Z^2\tau^4(1+4\kappa^2)}{\sigma^2+Z^2\tau^2(1+4\kappa^2)}.
\end{align}
Since $\langle U^2\rangle=\tau^2$, the minimum quantum prediction error is
\begin{align}
\epsilon^{(\mathrm{Q})} = \frac{\tau^2\sigma^2} {\sigma^2+Z^2\tau^2(1+4\kappa^2)}.
\label{gaussian-prediction-error-direct}
\end{align}

For $\kappa=0$, the optimal predictor reduces to the classical Gaussian conditional-mean predictor, and the prediction error becomes
\begin{align}
\epsilon^{(\mathrm{C})}=\frac{\tau^2\sigma^2}{\sigma^2+Z^2\tau^2}.
\end{align}
For $\kappa\ne0$, the optimal predictor additionally involves the momentum observable. Thus, although the classical probability distributions remain unchanged, the phase of the initial quantum state modifies the optimal measurement observable and reduces the prediction error.

\subsubsection{Quantum Fisher information for Gaussian probabilities with $\omega(e)=\kappa\ln\big(\frac{p_E(e)}{p_E(0)}\big)$}

\textit{Access to the total system.---}We showed in the main text that for the controlled-translation operator, the parameter-dependent generator is $G= X \mathbbmss{I} \otimes \bm{P}$. Since the global state
is pure, its quantum Fisher information is
\begin{align}
\mathpzc{F}^{(\mathrm{Q})} =4X^2\Delta_\phi^2\bm{P}.
\end{align}
Calculating the average using the state in Eq.~\eqref{phi-p-depend-phase}, we obtain
\begin{align}
\mathpzc{F}^{(\mathrm{Q})} =\frac{X^2}{\sigma^2}(1+4\kappa^2).
\label{gaussian-qfi}
\end{align}
At $\kappa=0$, this equals the CFI of the Gaussian residual distribution for estimating $b$. The additional term for $\kappa\ne0$ arises from the parameter-dependent phase in the initial superposed state.
\\

\textit{Access only to subsystem $E$.---}For the reduced state $\varrho_E(b)=\int du\,p_U(u)\,|\tilde\phi(u)\rangle\langle\tilde\phi(u)|$, the state $|\tilde\phi(u)\rangle$ depends on $b$ and $u$ only through $s=f(Xb+Zu)$, so on states $|\tilde{\phi}(u)\rangle$ we have $\partial_b= (\partial_b s)\partial_s$ and $\partial_u=(\partial_u s)\partial_s$. Since $\partial_b s =X f'(s)$ and $\partial_u s =Z f'(s)$, it is concluded that on states $|\tilde{\phi}(u)\rangle$ the relation $\partial_b=(X/Z)\,\partial_u$ holds. Hence, 
$
\partial_b \varrho_E(b)=\frac{X}{Z}\int du\,p_U(u)\, \partial_u (|\tilde\phi(u)\rangle\langle\tilde\phi(u)|).
$
Using the integrating by parts and since the boundary terms vanish we get to
$$
\partial_b \varrho_E(b)=-\frac{X}{Z}\int du\,\partial_u p_U(u)\, |\tilde\phi(u)\rangle\langle\tilde\phi(u)|= \frac{X}{Z \tau^2} \int du\, u p_U(u)\, |\tilde\phi(u)\rangle\langle\tilde\phi(u)|
$$
where we have used Eq.~\eqref{gaussian-pu} to obtain $\partial_u p_U(u)=-(u/\tau^2)\,p_U(u)$ . From the relation for $K_E$ in the Eq.~\eqref{K_E-SI}, we obtain
\begin{align}
\partial_b\varrho_E=\frac{X}{Z\tau^2}\,K_E.
\end{align}
Since $K_E=(O_E^\ast\varrho_E+\varrho_EO_E^\ast)/2$, the SLD is $L_b=\frac{X}{Z\tau^2}O_E^\ast$, and using Eq.~\eqref{Gaussian-MSE-SI} we have $\mathrm{Tr}[\varrho_E O_E^{\ast2}]=\mathrm{Tr}[K_EO_E^\ast]=\tau^2-\epsilon^{(\mathrm Q)}$. Hence
\begin{align}
\mathpzc F_E^{(\mathrm Q)}=\mathrm{Tr}[\varrho_EL_b^2]=\frac{X^2}{Z^2\tau^4}\Big(\tau^2-\epsilon^{(\mathrm Q)}\Big).
\label{estimate-predict-relation}
\end{align}
Interestingly, for the case of Gaussian priors, this relation between prediction and restricted estimation errors holds for any function $f$, which means in both QLMM and QNLMM modeling. It is also valid in classical regime. Inserting Eq.~\eqref{gaussian-prediction-error-direct} into the above relation yields
\begin{align}
\mathpzc F_E^{(\mathrm Q)}=\frac{X^2(1+4\kappa^2)}{\sigma^2+Z^2\tau^2(1+4\kappa^2)}.
\end{align}
In the classical model the marginal probability distribution $p(y)$ is a normal distribution function as $\sim\mathcal N\big(Xb,\sigma^2+Z^2\tau^2\big)$, so
\begin{align}
\mathpzc F_E^{(\mathrm C)}=\frac{X^2}{\sigma^2+Z^2\tau^2},
\end{align}
which is equal to $\mathpzc F_E^{(\mathrm Q)}$ at $\kappa=0$. Hence Eq.~\eqref{estimate-predict-relation} holds also for the equivalent classical errors. 

\subsubsection{Estimation and prediction errors with repetition}
In a real mixed-model experiment a single individual is observed several times, and all observations share the same random effect $u$ but have independent residual errors. In the classical model this means
\begin{align}
y_i = Xb + Zu + e_i, \qquad i=1,\dots,M.
\label{rep-classical-model}
\end{align}
We assume $u\sim\mathcal N(0,\tau^2)$ and $e_i\sim\mathcal N(0,\sigma^2)$ are identical independent normal distributions. In the QLMM this is the $M$-copy circuit of the main text, where we have one control system $U$ and $M$ target systems $E_1,\dots,E_M$, each prepared in the same Gaussian state $|\phi\rangle$ of Example~II, with the controlled translation $e^{-i\bm S_b\otimes \bm P_{\rm tot}}$, $\bm P_{\rm tot}=\sum_i \bm P_i$. We keep $X$, $Z$, $\tau$, $\sigma$ and the phase $\omega(e)=-\kappa e^2/(2\sigma^2)$ as in Example~II. 

\textit{Classical prediction with repetition.---}The optimal classical predictor $\hat u(\vec y)$ is the conditional mean $\hat u(\vec y):= \sum _u u p(u | y_1, y_2,\cdots,y_M)= \frac{\sum_u  u p(u) p(y_1|u) p(y_2|u)\cdots p(y_M|u) }{\sum_u p(u) p(y_1|u) p(y_2|u)\cdots p(y_M|u)}$, which becomes 
\begin{align}
\hat u(\vec y) =\frac{Z\tau^2}{\sigma^2+MZ^2\tau^2}\textstyle{\sum}_{i=1}^{M}(y_i-Xb) =\frac{MZ\tau^2}{\sigma^2+MZ^2\tau^2}\,(\bar y-Xb).
\end{align}
where $\bar y = \sum_i y_i /M$ and the prediction error is 
\begin{align}
\epsilon^{(\mathrm C)}_M=\frac{\tau^2\sigma^2}{\sigma^2+MZ^2\tau^2}.
\label{eps-C-M}
\end{align}

\emph{Classical estimation with repetition.---}Since $\bar y\sim\mathcal N\big(Xb,\;Z^2\tau^2+\sigma^2/M\big)$, the Fisher information about $b$ from the data alone, i.e., $u$ not observed, is
\begin{align}
\mathpzc F^{(\mathrm C)}_{E,M}=\frac{X^2}{Z^2\tau^2+\sigma^2/M}=\frac{MX^2}{\sigma^2+MZ^2\tau^2}.
\label{FC-E-M}
\end{align}
If $u$ was also accessible, we would instead have $\mathpzc F^{(\mathrm C)}_M=MX^2/\sigma^2$.

\textit{Quantum prediction with repetition.---}The conditional wavefunction of the $M$ copies is obtained from Eq.~\eqref{prob-amplitude-xi} as 
\begin{align}
\textstyle{\prod}_{i=1}^M\xi_E(y_i)
=(2\pi\sigma^2)^{-M/4}\exp[-\frac{(1+2i\kappa)}{4\sigma^2}\textstyle{\sum}_{i=1}^M (y_i-Xb-Zu)^2 ].
\end{align}

To obtain the optimal predictor, we use an ansatz similar as in the single copy case
\begin{align}
O^{\ast}_{E_M}=\alpha_M\textstyle{\sum}_{i=1}^M (\bm E_i -Xb\,\mathbbmss I )+\beta_M\,\bm P_{\rm tot},
\label{OE-M}
\end{align}
and obtain the coefficients as
\begin{align}
\alpha_M&=\frac{Z\tau^2(1+4\kappa^2)}{\sigma^2+M Z^2\tau^2(1+4\kappa^2)},\\
\beta_M&=\frac{4\kappa Z\tau^2\sigma^2}{\sigma^2+M Z^2\tau^2(1+4\kappa^2)}.
\end{align}
For $M=1$ this reduces to Eq.~\eqref{gaussian-optimal-predictor-direct}. The expectation values in the conditional state are $\langle \sum_i(\bm E_i -Xb\,\mathbbmss I )\rangle=M Zu$ and $\langle\bm P_{\rm tot}\rangle=0$, so
$\mathrm{Tr}[K_{E_M}O^\ast_{E_M}]=\alpha_M M Z\tau^2$ and
\begin{align}
\epsilon^{(\mathrm Q)}_M=\tau^2-\alpha_M M Z\tau^2
=\frac{\tau^2\sigma^2}{\sigma^2+MZ^2\tau^2(1+4\kappa^2)}.
\label{eps-Q-M}
\end{align}

\textit{Quantum estimation.---}The generator of the variation in parameter $b$ is $G=-iX\bm P_{\rm tot}$, and for $M$ separable copies $\Delta^2\bm P_{\rm tot}=M\Delta^2_\phi\bm P=M(1+4\kappa^2)/(4\sigma^2)$. Therefore
\begin{align}
\mathpzc F^{(\mathrm Q)}_M=4X^2\Delta^2\bm P_{\rm tot}=\frac{MX^2}{\sigma^2}(1+4\kappa^2),
\end{align}
which is the classical value $MX^2/\sigma^2$ multiplied by $1+4\kappa^2$.

With access only to systems $E_1,\dots,E_M$ we obtain:
\begin{align}
\mathpzc F^{(\mathrm Q)}_{E,M}=\frac{MX^2(1+4\kappa^2)}{\sigma^2+MZ^2\tau^2(1+4\kappa^2)}.
\label{FQ-E-M}
\end{align}
The relation between restricted estimation and prediction derived for $M=1$ remains valid for any $M$ and in both quantum and classical settings:
$\mathpzc F_{E,M}=\frac{X^2}{Z^2\tau^4}\big(\tau^2-\epsilon_M\big)$.

\subsubsection{Initially entangled $E$ systems}
\label{sec:ex1-entangled}

Instead of $M$ separable copies, the $M$ target systems are prepared in the momentum-entangled state of the main text
\begin{align}
|\phi^g_M\rangle=\textstyle{\int} dk\, g(k)\,|k\rangle^{\otimes M},
\end{align}
where $\bm P|k\rangle=k|k\rangle$ and $g(k)= \textstyle{\sum}_{e} \sqrt{p_E(e)}\, e^{i \omega(e)}e^{-i k e}$ is the Fourier transform of $\phi(e)=(2\pi\sigma^2)^{-1/4}\exp[-(1+2i\kappa)e^2/(4\sigma^2)]$ of Example~II, leading to 
\begin{align}
g(k)=N\exp\!\big[-a(1-2i\kappa)k^2\big],
\label{g-gauss}
\end{align}
where $N$ is the normalization factor such that $\int dk\, |g(k)|^2=1$ and 
\begin{align}
a:=\frac{\sigma^2}{1+4\kappa^2}.
\end{align}
Hence $|g(k)|^2$ is Gaussian with zero mean and
\begin{align}
\mathrm{Var}_g(k)=\frac{1+4\kappa^2}{4\sigma^2}=\Delta^2_\phi\bm P .
\end{align}
The controlled translation is $e^{-i\bm S_b\otimes\bm P_{\rm tot}}$ with $\bm P_{\rm tot}=\sum_i\bm P_i$, and we write $s:=Xb+Zu$. Since $\bm P_{\rm tot}|k\rangle^{\otimes M}=Mk|k\rangle^{\otimes M}$, the conditional state of the targets is
\begin{align}
|\tilde\phi(u)\rangle=e^{-is\bm P_{\rm tot}}|\phi^g_M\rangle=\textstyle{\int} dk\, g(k)\,e^{-iMks}\,|k\rangle^{\otimes M}.
\label{ent-cond-state}
\end{align}

We next obtain $\varrho_E$ and $K_E$. 
With $u\sim\mathcal N(0,\tau^2)$, Eq.~\eqref{ent-cond-state} gives for $\varrho_E=\int du\,p_U(u)|\tilde\phi(u)\rangle\langle\tilde\phi(u)|$ the matrix elements $\varrho_E(k,k')=g(k)g^\ast(k')\int du\,p_U(u)\,e^{-iM(k-k')(Xb+Zu)}$. Using $\int du\,p_U(u)e^{-i M Z u (k-k')}=e^{-\tau^2 M^2 Z^2(k-k')^2/2}$ and $\int du\,u\,p_U(u)e^{-i M Z u (k-k')}=-i\tau^2 MZ (k-k')\,e^{-\tau^2 M^2 Z^2 (k-k')^2/2}$
\begin{align}
\varrho_E(k,k')&=g(k)g^\ast(k')\,e^{-iM(k-k')Xb}\,e^{-M^2Z^2\tau^2(k-k')^2/2},
\label{ent-rho}\\
K_E(k,k')&=-iMZ\tau^2\,(k-k')\,\varrho_E(k,k').
\label{ent-K}
\end{align}
Introduce $\Delta:=k-k'$ and $S:=k+k'$. Then $k^2+k'^2=(S^2+\Delta^2)/2$ and $k^2-k'^2=S\Delta$, and Eq.~\eqref{g-gauss} gives
\begin{align}
\varrho_E(k,k')=N^2\exp\big[-\tfrac a2(k+k')^2-\tfrac c2(k-k')^2+2i\kappa a\,(k+k')(k-k')-iMXb\,(k-k')\big],
\label{ent-rho-exp}
\end{align}
where 
\begin{align}
 c:=a+M^2Z^2\tau^2.
\end{align}

The coefficients of the optimal predictor in this case are modified as
\begin{align}
\alpha^{\mathrm{ent}}_M=\frac{M^2Z\tau^2(1+4\kappa^2)}{\sigma^2+M^2Z^2\tau^2(1+4\kappa^2)},\qquad
\beta^{\mathrm{ent}}_M=\frac{4\kappa Z\tau^2\sigma^2}{\sigma^2+M^2Z^2\tau^2(1+4\kappa^2)}.
\label{ent-alpha-beta}
\end{align}
For $M=1$ these reduce to Eqs.~\eqref{gaussian-alpha-direct} -- \eqref{gaussian-beta-direct}.

\textit{Quantum prediction error.---}In the conditional state~\eqref{ent-cond-state}, $\langle\bm P_{\mathrm{tot}}\rangle=M\int dk\,k |g|^2=0$, and $\langle\bar{\bm E}-Xb\rangle=Zu$. Therefore, $\mathrm{Tr}[K_EO^\ast]=\int du\,u\,p_U(u)\,\alpha Zu=\alpha^{\rm ent}_MZ\tau^2$ and
\begin{align}
\epsilon^{(\mathrm Q)}_{M,\rm ent}=\tau^2-\alpha^{\rm ent}_MZ\tau^2
=\frac{\tau^2\sigma^2}{\sigma^2+M^2Z^2\tau^2(1+4\kappa^2)} .
\label{eps-Q-ent}
\end{align}

\textit{Quantum estimation: Total system---}The generator is $G=-iX\bm P_{\rm tot}$, so with $\Delta^2\bm P_{\rm tot}=M^2\mathrm{Var}_g(k)$,
\begin{align}
\mathpzc F^{(\mathrm Q)}_{M,\rm ent}=4X^2M^2\mathrm{Var}_g(k)=\frac{M^2X^2}{\sigma^2}(1+4\kappa^2).
\end{align}

\textit{Quantum estimation: Access to subsystem $E$---} The conditional states depend on $b$ and $u$ only through $s=Xb+Zu$, so $\partial_b=(X/Z)\partial_u$ on them. Integrating by parts in $u$ and using $\partial_up_U=-(u/\tau^2)p_U$,
\begin{align}
\partial_b\varrho_E=\frac{X}{Z\tau^2}K_E=\frac{X}{Z\tau^2}\,\frac{O^\ast\varrho_E+\varrho_EO^\ast}{2},
\end{align}
 Thus the SLD is $L_b=\frac{X}{Z\tau^2}O^\ast_{E_M}$. Using $\mathrm{Tr}[\varrho_EO^{\ast2}]=\mathrm{Tr}[K_EO^\ast]=\tau^2-\epsilon^{(\mathrm Q)}_{M,\rm ent}$,
\begin{align}
\mathpzc F^{(\mathrm Q)}_{E,M,\rm ent}=\frac{X^2}{Z^2\tau^4}\Big(\tau^2-\epsilon^{(\mathrm Q)}_{M,\rm ent}\Big)
=\frac{M^2X^2(1+4\kappa^2)}{\sigma^2+M^2Z^2\tau^2(1+4\kappa^2)},
\end{align}
and in terms of the achievable error,
\begin{align}
\frac{1}{\mathpzc F^{(\mathrm Q)}_{E,M,\rm ent}}=\frac{Z^2\tau^2}{X^2}+\frac{\sigma^2}{M^2(1+4\kappa^2)X^2}.
\end{align}
The noise term shrinks as $1/M^2$ (Heisenberg scaling), but the floor $Z^2\tau^2/X^2$ is untouched. With one individual, $b$ and $u$ appear in the data only through $Xb+Zu$.

\subsection{Details of Example III: A QNLMM with Gaussian probabilities and $f(x)=x^2$ and $\omega(e)=\kappa\ln\big(\frac{p_E(e)}{p_E(0)}\big)$}
We now consider the nonlinear model
\begin{align}
y=(Xb+Zu)^2+e,
\label{quadratic-mixed-model}
\end{align}
with the same Gaussian distributions and phase as above. The controlled unitary is
\begin{align}
V_{f}=\exp [-i(Xb+Z\bm U)^2\otimes\bm{P}].
\label{quadratic-controlled-unitary}
\end{align}
The corresponding conditional state is
\begin{align}
|\tilde\phi_f(u)\rangle_E=\textstyle{\int}_{-\infty}^{\infty}dy\,\sqrt{p_E\big(y-(Xb+Zu)^2\big)} e^{i\omega (y-(Xb+Zu)^2 )}|y\rangle_E.
\label{quad-cond}
\end{align}
For the probability-dependent phase in Eq.~\eqref{gaussian-probability-phase-direct}, its wavefunction is
\begin{align}
\langle y|\tilde\phi_f(u)\rangle=\frac{1}{(2\pi\sigma^2)^{1/4}}\exp\Big[-\frac{\big(y-(Xb+Zu)^2\big)^2}{4\sigma^2}-i\frac{\kappa\big(y-(Xb+Zu)^2\big)^2}{2\sigma^2}\Big].
\end{align}
To show that nonlinearity of the function $f$ can lead to higher prediction error we consider the special case that the fixed effect is vanishing, i.e., the case of $b=0$. 
\subsubsection{Prediction for the QNLMM with function $f(x)=x^2$ at $b=0$}

For $b=0$, it is evident from Eq.~\eqref{quad-cond} that the states $|\tilde\phi_f(u)\rangle_E$ depend on $u$ only through $u^2$.
Consequently,
\begin{align}
|\tilde\phi_f(u)\rangle_E=|\tilde\phi_f(-u)\rangle_E.
\end{align}
Furthermore, we can see from the relation 
\begin{align}
K_E=\textstyle{\int}_{-\infty}^{\infty}du\,u p_U(u) |\tilde\phi_f(u)\rangle\langle\tilde\phi_f(u)|,
\end{align}
since $p_U(u)=p_U(-u)$ and $|\tilde\phi_f(-u)\rangle= |\tilde\phi_f(-u)\rangle$, for each term in the interval there is an equivalent term with negative sign, therefore the integral vanishes and
\begin{align}
K_E=0.
\end{align}
Hence $O_E^{\ast}$ should be zero on the support of $\varrho_E$ and then we can choose
\begin{align}
O_E^{\ast}=0.
\end{align}
In this case, the optimal prediction error for predicting random effect $u$ is thus,
\begin{align}
\epsilon^{(\mathrm{Q})} =\langle U^2 \rangle =\tau^2.
\label{quadratic-prediction-error}
\end{align}
This result holds for every value of $\kappa$ and for any number of copies. Measurements on subsystem $E$ can at most reveal information about $|u|$, but cannot reveal the sign of $u$. For a symmetric prior, this leaves the conditional mean of $u$ equal to zero.

\subsubsection{QFI for the QNLMM with $f(x)=x^2$}
For a general differentiable function $f$, the generator for estimating $b$ is $G= Xf'(Xb+Z\bm U)\otimes\bm{P}$. In the present phase convention, $\langle\bm{P}\rangle_\phi=0$, so the QFI is
\begin{align}
\mathpzc{F}^{(\mathrm{Q})} =4X^2 \langle \big(f'(Xb+ZU)\big)^2 \rangle_{\psi}\langle\bm{P}^2\rangle_\phi.
\label{general-nonlinear-qfi}
\end{align}
For $f(x)=x^2$, $f'(x)=2x$, and hence
\begin{align}
\mathpzc{F}^{(\mathrm{Q})} &=16X^2 \langle (Xb+ZU)^2\rangle_{\psi} \frac{1+4\kappa^2}{4\sigma^2}\nonumber\\
&=4\, \sigma^{-2} X^2 ((Xb)^2+Z^2\tau^2 ) (1+4\kappa^2).
\end{align}
In particular, at $b=0$,
\begin{align}
\mathpzc{F}^{(\mathrm{Q})} =4 \sigma^{-2} X^2Z^2\tau^2 (1+4\kappa^2).
\end{align}
Thus, the quadratic nonlinearity can yield a nonzero, and potentially large, the QFI for estimating $b$, even though the signed random effect is not predictable at $b=0$. 

\section{Details of binary random effect example: QLMM and QNLMM}
We assume $u$ is a binary random variable with probability distribution $p_U(u_1)=q$ and $p_U(u_2)=1-q$, 
hence 
$$\bm{U}=u_1 |u_1\rangle\langle u_1|+u_2 |u_2\rangle\langle u_2|, $$ 
is a qubit observable and the corresponding qubit state becomes
$$|\psi\rangle= \sqrt{q} |u_1\rangle+ \sqrt{1-q} |u_2\rangle.$$
We omitted $\theta(u)$ phases because they do not have any role in estimation and prediction scenarios. We also assume that the noise $e$ is a continuous variable with Gaussian probability distribution 
\begin{align}
p_E(e)&=\frac{1}{\sqrt{2\pi\sigma^2}} \exp\big(-\frac{e^2}{2\sigma^2}\big).
\end{align}
The initial state of subsystem $E$ is therefore chosen to be 
\begin{align}
|\phi\rangle_E =\textstyle{\int}_{-\infty}^{\infty}de\, (2\pi\sigma^2)^{-1/4} \exp[ -\frac{e^2}{4\sigma^2} +i \omega(e)] |e\rangle_E.
\label{phi-p-depend-phase}
\end{align}
The state of the total system after applying the QLMM operator becomes
\begin{align}
|\Psi\rangle= \sqrt{q}\, |u_1\rangle \otimes e^{-i s_b(u_1)\bm{P}} |\phi\rangle_E+\sqrt{1-q}\,|u_2\rangle \otimes e^{-i s_b(u_2)\bm{P}} |\phi\rangle_E,
\end{align}
where $ s_b(u):= f(Xb+Zu)$. The aim is to illustrate our results for the qubit observable case in both QLMM and QNLMM models. 
\\

\textit{QLMM.---}In the linear modeling $f$ is identity function and $ s_b(u)$ becomes $s_b(u)=Xb+Zu$. Using the results in Appendix\,\ref{comp-Q-C} we note that $|\tilde{\phi}(u)\rangle = e^{-i (Xb+Zu) \bm{P}}|\phi\rangle$, and $\langle\tilde\phi(u_1)|\tilde\phi(u_2)\rangle= \langle\phi| e^{-i Z(u_2-u_1)\bm{P}}|\phi\rangle= \sum_e \sqrt{p_E(e)p_E(e+Z(u_2-u_1))}\, e^{i[\omega(e+Z(u_2-u_1))-\omega(e)]}$. The median $e_0$ of $c(e):=\sqrt{p_E(e)\,p_E(e+\Delta)}$ with $\Delta: =Z(u_2-u_1)$ is obtained as $e^{\ast}=-\Delta/2$ for $\Delta>0$.
Hence by choosing $D(e)=\omega(e+\Delta)-\omega(e)$ such that $D(e)=0\,  [e \leqslant e^{\ast}]$ and $D(e)=\pi\, [e>e^{\ast}]$ the positive and negative contributions cancel out the overlap. This means that $\omega(e)$ is a periodic function for $e\leqslant -\Delta/2$ such that $\omega(e+\Delta)=\omega(e)$ and is an increasing function $\omega(e+\Delta)=\omega(e)+\pi$ for $e > -\Delta/2$. A choice of function that satisfies these conditions is as follows
\begin{align}
\omega(e)=\pi\,\max\Big(0,\Big\lceil\tfrac{e+\Delta/2}{\Delta}\Big\rceil-1\Big).
\end{align}
This leads to $e^{i\omega(e)}=+1$ for $e\leqslant\Delta/2$ and alternating in sign on consecutive intervals of length $\Delta$ for $e>\Delta/2$. In this case the optimal predictor is $O_E^\ast=u_1|\tilde\phi(u_1)\rangle\langle\tilde\phi(u_1)|+u_2|\tilde\phi(u_2)\rangle\langle\tilde\phi(u_2)|$ and prediction error is zero.

\textit{Classical prediction error.---}The optimal classical predictor is the conditional mean of $u$, and the error is the mean conditional variance. In the binary case, using $p(u_1|y)= 1- p(u_2|y)$ it is possible to show that $\mathrm{Var}(u|y)=(u_2-u_1)^2 p(u_1|y) p(u_2|y)$. Therefore
\begin{align}
\epsilon^{(\mathrm C)}
&=\sum_y p(y)\,\mathrm{Var}(u|y)
=(u_2-u_1)^2\, q(1-q)\int dy\,
\frac{p_E(y-Xb-Zu_1)\,p_E(y-Xb-Zu_2)}{p(y)},
\label{mse-binary}
\end{align}
where we have used the Bayes' rule and $p(y)=q\,p_E(y-Xb-Zu_1)+(1-q)\,p_E(y-Xb-Zu_2)$. For Gaussian $p_E$, we find 
\begin{align}
p(u_2|y)=\Big[1+\tfrac{q}{1-q}\exp\!\Big(\tfrac{Z(u_1-u_2)}{\sigma^2}\big(y-Xb-\tfrac{Z(u_1+u_2)}{2}\big)\Big)\Big]^{-1}
\end{align}
and $p(u_1|y)=1-p(u_2|y)$. For $u_{1,2}=\mp1$ and $q=1/2$ this gives the classical predictor as $\hat u(y)=\tanh\!\big(Z(y-Xb)/\sigma^2\big)$ and from Eq.~\eqref{mse-binary} or equivalently from Eq.~\eqref{class-MSE} which leads to $\epsilon^{(\mathrm C)}= \sum_u u^2 p(u)-\int dy\,p(y)\,\hat u(y)^2$, we obtain
\begin{align}
\epsilon^{(\mathrm C)}
=\int dy\,\frac{2\,p_E(y-Xb-Z)\,p_E(y-Xb+Z)}{p_E(y-Xb-Z)+p_E(y-Xb+Z)}=1-\int dy\,p(y)\tanh^2\!\Big(\frac{Z(y-Xb)}{\sigma^2}\Big).
\end{align}
It is nonzero for every finite $Z/\sigma$. When $Z/\sigma\to0$ the integral tends to $1$ which is equivalent to $\mathrm{Var}(u)= q(1-q)(u_2-u_1)^2$ which means no information for prediction.

\textit{QNLMM: Prediction.---}To show that nonlinearity cannot improve prediction for qubit observables, we assume $f$ is a nonlinear function such that $f(Xb+Zu_1)=f(Xb+Zu_2)= :s_b(u)$. In this case we find 
\begin{align}
|\Psi\rangle= |\psi\rangle \otimes e^{-i s_b(u)\bm{P}}|\phi\rangle,
\end{align}
and 
\begin{align}
\varrho_E=e^{-i s_b(u)\bm{P}}|\phi\rangle \langle\phi| e^{i s_b(u)\bm{P}}.
\end{align}
Hence, from the definition in Eq.~\eqref{sigma_B_SM} we obtain 
\begin{align}
K_E= (u_1 q+ u_2 (1-q)) \varrho_E \equiv \langle \bm{U} \rangle_{\varrho_U} \varrho_E,
\end{align}
where 
\begin{align}
\langle \bm{U} \rangle_{\varrho_U}= u_1 q+ u_2 (1-q).
\end{align}
Hence the optimal prediction operator 
$$O_E^{\ast}= \langle \bm{U} \rangle_{\varrho_U} \mathbbmss{I}$$
is proportional to identity (constant guess). Therefore,
$$\epsilon^{\mathrm{(Q)}} = \Delta^2_{\varrho_U}\bm{U}= q(1-q)(u_2-u_1)^2,$$
which means that measurements on $E$ cannot gain any information about measurements on $\bm{U}$. 
\\

\textit{QNLMM: Estimation with access to subsystem $E$.---}For estimating $b$, since the QFI calculation involves derivative, one should be careful that while the value of $f$ is equal for both $u_1$ and $u_2$, its derivative can differ at these two points: $f'(Xb+Zu_1)\neq f'(Xb+Zu_2)$. Hence we should note that
\begin{align}
\varrho_E &=  q  e^{-i s_b(u_1)\bm{P}}|\phi\rangle \langle\phi| e^{i s_b(u_1)\bm{P}} + (1-q)  e^{-i s_b(u_2)\bm{P}}|\phi\rangle \langle\phi| e^{i s_b(u_2)\bm{P}}.
\label{alpha}
\end{align}
From this we have 
\begin{align}
\partial_b \varrho_E=  -i q X f'(Xb+Zu_1)  [\bm{P},e^{-i s_b(u_1)\bm{P}}|\phi\rangle \langle\phi| e^{i s_b(u_1)\bm{P}}]-i (1-q) X f'(Xb+Zu_2)  [\bm{P}, |u_2\rangle\langle u_2|\otimes  e^{-i s_b(u_2)\bm{P}}|\phi\rangle \langle\phi| e^{i s_b(u_2)\bm{P}}].
\end{align}
Now we apply the equality $s_b(u_1)=s_b(u_2)=\alpha$ and obtain 
\begin{align}
\partial_b \varrho_E=  -i X c  [\bm{P},e^{-i s_b(u_1)\bm{P}}|\phi\rangle \langle\phi| e^{i s_b(u_1)\bm{P}}] \equiv -i X c  [\bm{P},e^{-i \alpha \bm{P}}|\phi\rangle \langle\phi| e^{i \alpha \bm{P}}],
\end{align}
where 
\begin{align}
c=q f'(Xb+Zu_1)+(1-q) f'(Xb+Zu_2).
\label{c-define}
\end{align}
From Eq.~\eqref{alpha} we can also find
\begin{align}
\partial_b \varrho_E  \equiv   X c \, \partial_{\alpha} \varrho_E = c\,X\, \frac{L_{\alpha}  \varrho_E+  \varrho_E L_{\alpha}}{2}.
\end{align}
It follows that $L_b=  X c L_{\alpha}$. Since $\varrho_E$ is a pure state, we know that the SLD for estimating $\alpha$ is $L_{\alpha}= 2\partial_{\alpha}\varrho_E=-2 i [\bm{P},e^{-i \alpha \bm{P}}|\phi\rangle \langle\phi| e^{i \alpha \bm{P}}]$.
We therefore obtain the QFI of the reduced system as $\mathpzc{F}_{E}^{(\mathrm{Q})}=4 c^2 X^2\Delta_\phi^2\bm{P}$. This leads to an enhancement in estimation precision when $c \geqslant 1$ in QNLMM compared to the QLMM.
\\

\textit{QNLMM: Estimation with access to the total system.---}With access to the total system the QFI is obtained as 
\begin{align}
\mathpzc{F}^{(\mathrm{Q})} 
&= 4 X^2 \big(\langle (f'(\bm{S}_b))^2 \rangle_{\psi} \langle \bm{P}^2 \rangle_{\phi}- \langle f'(\bm{S}_b) \rangle_{\psi}^2 \langle \bm{P} \rangle_{\phi}^2 \big)\\
&= 4 X^2 \big(d \langle \bm{P}^2 \rangle_{\phi}  - c^2 \langle \bm{P} \rangle_{\phi}^2 \big),\\
&= 4 X^2 [d\, \Delta_{\phi}^2 \bm{P}  -  q(1-q) (f'(Xb+Zu_1)-f'(Xb+Zu_2))^2 \langle \bm{P} \rangle_{\phi}^2]
\end{align}
where 
\begin{align}
d= \big(q [f'(Xb+Zu_1)]^2 + (1-q)  [f'(Xb+Zu_2)]^2\big),
\end{align}
and $c$ is given in Eq.~\eqref{c-define}.

\textit{Classical CFI.---} 
In the classical mixed model with only $y$ observed, $y$ has the distribution
\begin{align}
p(y)=q\,p_E\big(y-f(Xb+Zu_1)\big)+(1-q)\,p_E\big(y-f(Xb+Zu_2)\big).
\end{align}
The CFI is, therefore,
\begin{align}
\mathpzc F^{(\mathrm C)}_E
= c^{2} X^2 \int_{-\infty}^{\infty} de\,\frac{(\partial_e p_E(e))^2}{p_E(e)} .
\end{align}
\end{document}